\documentclass[12pt]{article}
\usepackage{makeidx}
\usepackage{amsfonts}
\usepackage{amssymb}
\usepackage{amsmath}
\usepackage[numbers,sort&compress]{natbib}
\usepackage[colorlinks,citecolor=blue,urlcolor=blue]{hyperref}
\usepackage{graphicx,indentfirst,tabularx}
\usepackage{bm}
\usepackage{enumitem}
\usepackage{lmodern}
\usepackage{mathtools}
\usepackage{geometry}
\usepackage{booktabs}
\usepackage{array}
\usepackage{mathrsfs}

\newtheorem{theorem}{Theorem}

\newtheorem{definition}[theorem]{Definition}

\newtheorem{remark}[theorem]{Remark}

\newenvironment{proof}[1][Proof]{\noindent\textbf{#1.} }{\ \rule{0.5em}{0.5em}}
\input{tcilatex}
\begin{document}

\title{Random Mixture Generalized Linear Random Measures: Theory and
Extensions}
\author{Athanasios C. Micheas \thanks{%
Department of Statistics, University of Missouri, 146 Middlebush Hall,
Columbia, MO 65211-6100, USA, email: micheasa@missouri.edu}}
\maketitle

\begin{abstract}
This paper introduces a random mixture generalized linear random measure
model (random mixture GLRMM), which extends conventional generalized linear
random measure models by allowing the random intensity density to admit a
finite, potentially random, mixture representation. This formulation
accommodates multiple latent mechanisms, each with its own regression
parameters and random effects, providing a flexible framework for modeling
complex heterogeneity in stochastic intensities.

We establish the theoretical foundations of the proposed model on locally
compact, second countable Hausdorff spaces and derive its Laplace
functional. We further investigate its first and second order moment
properties, including factorial moment measures, product densities,
covariance measures, and pair correlation functions. We demonstrate that
several classical models, including Poisson regression, Poisson generalized
linear mixed effects models, and log-Gaussian Cox processes, arise as
special cases. Finally, we extend the framework beyond conditionally Poisson
processes to general random measures, including Gaussian random measures,
thereby establishing connections with classical linear regression and linear
mixed effects models. The proposed framework provides a unified and flexible
approach to modeling regression based random measures across general
discrete and continuous domains.
\end{abstract}

\textbf{Keywords}: Cox processes; Gaussian random measures; Generalized
linear random measure models; Laplace functional; Pair correlation function;
Poisson random measures; Random measures; Random mixture models.

\textbf{MSC Classification}: Primary 60G57; Secondary 60G55, 60G60

\section{Introduction}

\label{sec:introduction}Random measures provide a fundamental mathematical
framework for describing stochastic phenomena evolving over spatial,
temporal, and more general measurable domains. Among the most widely studied
examples are Poisson random measures and Cox processes, which have found
extensive applications in spatial statistics, epidemiology, ecology,
environmental sciences, reliability, and the analysis of event data. Their
flexibility stems from their ability to represent both the occurrence of
random events and the spatial or temporal heterogeneity governing their
distribution.

Standard treatments of these models and their mathematical properties can be
found in the texts by \cite{CoxIsham1980}, \cite{vanLieshout}, \cite%
{lantuejoul2001geostatistical}, \cite{LawsonDenison}, \cite{Moller2003}, 
\cite{MollerWaag2004}, \cite{DaleyVereJones2003}, \cite{DaleyVereJones2008}, 
\cite{Chiuetal2013}, \cite{Spodarev2013}, \cite{Diggle2013}, \cite%
{baddeley2016spatial}, \cite{LastPenrose2017} and \cite{kallenberg2017random}%
. For general point process theory on Poisson, Gibbs and Cox point processes
and their applications see the recent papers \cite{Micheas2014}, \cite%
{zhou2015spatio}, \cite{micheas2018sppmix}, \cite{LiLiuYing2018}, \cite%
{Micheas2019}, \cite{ChenMicheasHolan2020}, \cite{MogensenHansen2020}, \cite%
{AnderesMollerRasmussen2020}, \cite{ReissSchmidtHieber2020}, \cite%
{TangLi2021}, \cite{chen2022hierarchical}, \cite{WuMicheas2022}, \cite%
{Baddeley2022}, \cite{chen2022hierarchical}, \cite{Baetal2023}, \cite%
{GoncalvesDias2023}, \cite{WuMicheas2024}, \cite{Micheas2025}, \cite%
{wang2026inference} and the references therein.

In particular, Cox processes, also known as doubly stochastic Poisson
processes, extend the classical Poisson process by allowing its directing
intensity measure to be random. Conditional on this random measure, the
observed point process is Poisson, whereas marginally it exhibits dependence
and overdispersion induced by the randomness of the directing measure. This
construction provides a natural connection between latent stochastic
structures and observable point patterns and has motivated numerous
developments in spatial point process modeling, including log-Gaussian Cox
processes (see \cite{Moller1998}) and other covariate dependent random
intensity models.

A closely related development is the use of generalized linear models and
generalized linear mixed effects models for describing the relationship
between observed responses, covariates, and latent sources of heterogeneity.
These models combine systematic regression structures with random effects,
thereby accommodating unobserved variation across individuals, groups,
spatial locations, or experimental units. Their extension to random measures
provides a natural approach to modeling covariate dependent stochastic
intensities over general domains. In this setting, the intensity measure is
constructed through a link function applied to a predictor field containing
fixed effects and random effects.

Despite the flexibility of these approaches, a single component specific
predictor structure may be insufficient for representing complex
heterogeneity. In many applications, the observed intensity may reflect the
superposition of several latent mechanisms, each characterized by its own
regression parameters, random effects, and contribution to the overall
intensity. Moreover, the number and relative importance of these mechanisms
may themselves be uncertain.

Motivated by these considerations, this paper introduces a random mixture
generalized linear random measure model (random mixture GLRMM). The proposed
construction extends the conventional GLRMM by allowing the random intensity
density to admit a finite, potentially random, mixture representation.
Specifically, we establish a rigorous theoretical framework for the proposed
random mixture GLRMM and investigate its probabilistic and statistical
properties. In particular, the paper develops the following contributions.

First, we formulate the random mixture GLRMM on general locally compact,
second countable Hausdorff spaces. This provides a mathematically precise
setting for the construction of the random directing measure and the
associated Cox process. The use of a locally finite reference measure and an
explicit local finiteness condition ensures that the resulting directing
measure defines a valid locally finite point process. The formulation
accommodates both discrete observation spaces and continuous spatial or
temporal domains.

Second, we derive the Laplace functional of the random mixture GLRMM. The
Laplace functional provides a fundamental characterization of the
distribution of a random measure and is particularly useful for
investigating its probabilistic structure. In addition, we investigate the
first and second order moment properties of the random mixture GLRMM,
including factorial moment measures, associated product densities, the
covariance measure and the pair correlation function of the resulting point
process.

Third, we investigate important special cases of the proposed model. By
appropriate restrictions on the number of mixture components, weights, link
function, and random fields, the random mixture GLRMM recovers classical
Poisson regression, Poisson log-linear models, Poisson generalized linear
mixed effects models, and log-Gaussian Cox processes. These relationships
demonstrate that the proposed construction is not an isolated point process
model, but rather a flexible extension of well established regression based
intensity models.

Finally, since an extension of the framework beyond conditionally Poisson
observations will encapsulate more models, we generalize the framework to
allow the case of general random measures, including the all important
Gaussian random measures; these represent classical linear regression and
linear mixed effects models, and therefore, even such classic methods are
special cases of the proposed framework herein.

The remainder of the paper is organized as follows. Section \ref{sec:random
mixture-glrmm-theory} introduces the random mixture GLRMM and establishes
the underlying measure theoretic framework. We further derive its Laplace
functional and discuss the resulting probabilistic characterization. The
subsequent sections investigate the first and second order moment measures,
covariance structure, and pair correlation function. Section \ref%
{sec:motivatingex} presents explicit details of a random mixture GLRMM as a
motivating example. In Section \ref{sec:classical-models} we examine
important special cases and illustrate the relationship between the proposed
model and classical regression based point process models. In Section \ref%
{sec:distributional-glrmm} we discuss the random mixture distributional
GLRMM. Concluding remarks and discussion of possible extensions are given in
the last section.

\section{Random mixture GLRMM theory}

\label{sec:random mixture-glrmm-theory}In order to build the mathematically
rigorous foundation for random mixture GLRMMs, we collect first the
definitions of all the important quantities involved.

\subsection{Mathematical definitions and properties.}

We begin with a generalization of the random mixture Cox process of \cite%
{Micheas2025}.

\begin{definition}[Random mixture Cox process]
Let $S$ be a locally compact, second countable Hausdorff space, equipped
with its Borel $\sigma $-algebra $\mathcal{S}$, and let $\nu $ be a $\sigma $%
-finite Borel measure on $S$. Let $\Theta $ be a measurable parameter space,
and consider a family of nonnegative measurable functions 
\begin{equation*}
\{f_{\vartheta }:S\rightarrow \lbrack 0,\infty ):\vartheta \in \Theta \}.
\end{equation*}%
Let $K$ be an almost surely finite, $\mathbb{N}_{0}$-valued random variable.
Conditional on $K$, let $\vartheta _{1},\ldots ,\vartheta _{K}$ be random
parameters taking values in $\Theta $, and let $w_{1},\ldots ,w_{K}$ be
nonnegative random weights. Assume that the joint distribution of 
\begin{equation*}
(K,\vartheta _{1},\ldots ,\vartheta _{K},w_{1},\ldots ,w_{K})
\end{equation*}%
is specified, with no independence assumptions imposed among these random
quantities. Define the random intensity density 
\begin{equation*}
\lambda (s)=\sum_{j=1}^{K}w_{j}f_{\vartheta _{j}}(s),\qquad s\in S,
\end{equation*}%
where the empty sum is defined to be zero. Assume that $\lambda $ is jointly
measurable in the random outcome and $s$, and that 
\begin{equation*}
\int_{B}\lambda (s)\nu (ds)<\infty \qquad \text{almost surely}
\end{equation*}%
for every relatively compact Borel set $B\in \mathcal{S}$. Define the random
measure $\Lambda $ on $(S,\mathcal{S})$ by 
\begin{equation*}
\Lambda (B)=\int_{B}\lambda (s)\nu (ds),\qquad B\in \mathcal{S}.
\end{equation*}%
A point process $N$ on $S$ is called a \emph{random mixture Cox process}
directed by $\Lambda =\lambda \nu $ if, conditionally on $\Lambda $, $N$ is
a Poisson random measure with intensity measure $\Lambda $. Equivalently,
for any finite collection of pairwise disjoint Borel sets $B_{1},\ldots
,B_{m}\in \mathcal{S}$, the random variables 
\begin{equation*}
N(B_{1}),\ldots ,N(B_{m})
\end{equation*}%
are conditionally independent given $\Lambda $, and 
\begin{equation*}
N(B_{i})\mid \Lambda \sim \func{Poisson}\bigl(\Lambda (B_{i})\bigr),\qquad
i=1,\ldots ,m.
\end{equation*}
\end{definition}

This formulation allows arbitrary dependence between the mixture weights,
component parameters, and number of components. It also retains the
generality of arbitrary nonnegative measurable component functions, rather
than restricting them to exponential family components as in \cite%
{Micheas2025}. The definition of the generalized linear random measure model
follows.

\begin{definition}[Generalized linear random measure model]
Let $E$ be a locally compact, second countable Hausdorff space, equipped
with its Borel $\sigma $-algebra $\mathcal{E}$, and let $M$ be a
nonnegative, locally finite Borel measure on $E$. Let $\mathbf{X}%
:E\rightarrow \mathbb{R}^{p}$ be a measurable covariate function, and let $g:%
\mathbb{R}\rightarrow (0,\infty )$ be a measurable link function.\newline
A generalized linear random measure model (GLRMM) is specified by a random
predictor field 
\begin{equation*}
\eta (s)=\mathbf{X}(s)^{\mathsf{T}}\mathbf{\beta }+Z(s),\qquad s\in E,
\end{equation*}%
where $\mathbf{\beta }\in \mathbb{R}^{p}$ is a parameter vector and $Z$ is a
real-valued random field. The associated random intensity density with
respect to $M$ is 
\begin{equation*}
\lambda (s)=g(\eta (s)),\qquad s\in E,
\end{equation*}%
and the corresponding random intensity measure is defined by 
\begin{equation*}
\Lambda (B)=\int_{B}g(\eta (s))\,M(ds),\qquad B\in \mathcal{E}.
\end{equation*}%
Assume that $\eta $ is jointly measurable in the random outcome and $s$, and
that 
\begin{equation*}
\int_{B}g(\eta (s))\,M(ds)<\infty \qquad \text{almost surely,}
\end{equation*}%
for every relatively compact Borel set $B\subseteq E$.\newline
A random measure $N$ on $E$ is said to follow a GLRMM if, conditionally on $%
\Lambda $, $N$ is a Poisson random measure with intensity measure $\Lambda $%
. In particular, $N$ is a locally finite Cox process directed by $\Lambda $.
\end{definition}

Now we define the random mixture GLRMM.

\begin{definition}[Random mixture GLRMM]
Let $E$, $\mathcal{E}$, $M$, $\mathbf{X}$, and $g$ satisfy the assumptions
of the generalized linear random measure model. Let $K$ be an almost surely
finite, $\mathbb{N}_{0}$-valued random variable. Conditional on $K$, let 
\begin{equation*}
(\beta _{1},Z_{1}),\ldots ,(\beta _{K},Z_{K})
\end{equation*}%
be random component parameters and random fields, and let $w_{1},\ldots
,w_{K}$ be nonnegative random weights. Assume that their joint distribution,
including any dependence among the component parameters, random fields,
weights, and $K$, is specified. Define the random mixture predictor
components 
\begin{equation*}
\eta _{j}(s)=\mathbf{X}(s)^{\mathsf{T}}\mathbf{\beta }_{j}+Z_{j}(s),\qquad
j=1,\ldots ,K,\quad s\in E,
\end{equation*}%
and the random intensity density 
\begin{equation*}
\lambda (s)=\sum_{j=1}^{K}w_{j}g\bigl(\eta _{j}(s)\bigr)=\sum_{j=1}^{K}w_{j}g%
\bigl(\mathbf{X}(s)^{\mathsf{T}}\mathbf{\beta }_{j}+Z_{j}(s)\bigr),\qquad
s\in E,
\end{equation*}%
where the empty sum is defined to be zero. Assume that $\lambda $ is jointly
measurable in the random outcome and $s$, and that 
\begin{equation*}
\int_{B}\lambda (s)M(ds)<\infty \qquad \text{almost surely,}
\end{equation*}%
for every relatively compact Borel set $B\subseteq E$. The associated random
intensity measure is 
\begin{equation*}
\Lambda (B)=\int_{B}\sum_{j=1}^{K}w_{j}g\bigl(\mathbf{X}(s)^{\mathsf{T}}%
\mathbf{\beta }_{j}+Z_{j}(s)\bigr)M(ds),\qquad B\in \mathcal{E}.
\end{equation*}%
A random measure $N$ on $E$ is called a \emph{random mixture GLRMM} if,
conditionally on $\Lambda $, it is a Poisson random measure with intensity
measure $\Lambda $.\newline
Thus, the random mixture GLRMM defines a locally finite Cox process whose
directing random measure is generated by a finite random mixture of GLRMM
intensity components.
\end{definition}

We summarize the consequences of these definitions in the following remarks.

\begin{remark}[Common reference measure]
The mixture representation assumes that all component intensity measures are
absolutely continuous with respect to the same nonnegative, locally finite
Borel measure $M$. This allows the component intensity densities to be added
directly: 
\begin{equation*}
\lambda (s)=\sum_{j=1}^{K}w_{j}g(\eta _{j}(s)).
\end{equation*}%
If the components are instead defined with respect to different reference
measures, additional absolute continuity assumptions are required to express
their sum as a density with respect to a common reference measure.
\end{remark}

\begin{remark}[Local finiteness and $\protect\sigma $-finiteness]
Since $E$ is locally compact and second countable, it is $\sigma $-compact.
Therefore, the local finiteness condition 
\begin{equation*}
\int_{B}\lambda (s)\,M(ds)<\infty \qquad \text{almost surely,}
\end{equation*}%
for every relatively compact Borel set $B\subseteq E$ implies that the
directing random measure $\Lambda $ is almost surely $\sigma $-finite.
Consequently, the conditional Poisson random measure with intensity $\Lambda 
$ is well defined and locally finite almost surely.
\end{remark}

\begin{remark}[Two layers of randomness]
A random mixture GLRMM involves two distinct layers of randomness. The first
is the mixture randomness, which is induced by the random number of
components $K$, the random weights $w_{1},\ldots ,w_{K}$, the component
specific regression parameters $\mathbf{\beta }_{1},\ldots ,\mathbf{\beta }%
_{K}$, and the random fields $Z_{1},\ldots ,Z_{K}$. These quantities
determine the directing random intensity measure $\Lambda $.\newline
The second is the Cox process randomness, which generates the observed
random measure $N$ conditionally on $\Lambda $ through a Poisson random
measure with intensity $\Lambda $.\newline
Thus, the mixture mechanism randomizes the intensity, whereas the
conditional Poisson mechanism generates the observations given that
intensity.
\end{remark}

\begin{remark}[Notation]
Throughout, $\lambda $ denotes the random intensity density with respect to
the reference measure $M$, whereas $\Lambda $ denotes the associated
directing random measure. In particular, 
\begin{equation*}
\Lambda (ds)=\lambda (s)\,M(ds).
\end{equation*}%
This distinction is maintained consistently in the definitions of the GLRMM,
random mixture GLRMM, and random mixture Cox process.
\end{remark}

\subsection{Model specification and assumptions}

Let $E$ be a locally compact, second countable Hausdorff space, equipped
with its Borel $\sigma$-algebra $\mathcal{E}$, and let $M$ be a nonnegative,
locally finite Borel measure on $E$.

Let $\mathbf{X}:E\rightarrow \mathbb{R}^{p}$ be a measurable covariate
function, and let $g:\mathbb{R}\rightarrow (0,\infty )$ be a measurable link
function. Let $K$ be an almost surely finite, $\mathbb{N}_{0}$-valued random
variable. Conditional on $K$, let 
\begin{equation*}
\left\{ (w_{j},\mathbf{\beta }_{j},Z_{j}):j=1,\ldots ,K\right\} ,
\end{equation*}%
be a collection of random mixture weights, regression parameters, and
real-valued random fields, respectively. No independence assumptions are
imposed among these random quantities.

For each $j=1,\ldots ,K$, define the component predictor 
\begin{equation*}
\eta _{j}(s)=\mathbf{X}(s)^{\mathsf{T}}\mathbf{\beta }_{j}+Z_{j}(s),\qquad
s\in E.
\end{equation*}%
The random mixture intensity density is 
\begin{equation*}
\lambda (s)=\sum_{j=1}^{K}w_{j}g\left( \mathbf{X}(s)^{\mathsf{T}}\mathbf{%
\beta }_{j}+Z_{j}(s)\right) ,\qquad s\in E,
\end{equation*}%
where the empty sum is defined to be zero.

Assume that $\lambda $ is jointly measurable in the random outcome and $s$,
and that 
\begin{equation*}
\int_{B}\lambda (s)M(ds)<\infty \qquad \text{almost surely,}
\end{equation*}%
for every relatively compact Borel set $B\subseteq E$.

Define the directing random measure $\Lambda $ by 
\begin{equation*}
\Lambda (B)=\int_{B}\lambda (s)M(ds),\qquad B\in \mathcal{E}.
\end{equation*}%
Let $N$ be a random measure on $E$ such that, conditionally on $\Lambda $,
it is a Poisson random measure with intensity measure $\Lambda $: 
\begin{equation*}
N\mid \Lambda \sim \func{PRM}(\Lambda ),
\end{equation*}%
where $\func{PRM}(\Lambda )$ denotes a Poisson random measure with intensity
measure $\Lambda .$ Under these assumptions, $N$ is a locally finite random
mixture GLRMM.

\subsection{Laplace functional and consequences}

We first recall the Laplace functional of a Poisson random measure, i.e.,
the conditional Laplace functional. For a nonnegative measurable function $%
f:E\rightarrow \lbrack 0,\infty )$, the Laplace functional of a Poisson
random measure with intensity measure $\Lambda $ is 
\begin{equation*}
\mathcal{L}_{N\mid \Lambda }(f)=\mathbb{E}\left[ \exp \left\{
-\int_{E}f(s)\,N(ds)\right\} \middle|\Lambda \right] .
\end{equation*}%
The fundamental identity for Poisson random measures gives 
\begin{equation*}
\ \mathcal{L}_{N\mid \Lambda }(f)=\exp \left\{ -\int_{E}\left(
1-e^{-f(s)}\right) \Lambda (ds)\right\} .
\end{equation*}%
Since 
\begin{equation*}
\Lambda (ds)=\lambda (s)M(ds),
\end{equation*}%
we obtain 
\begin{equation*}
\mathcal{L}_{N\mid \Lambda }(f)=\exp \left\{ -\int_{E}\left(
1-e^{-f(s)}\right) \lambda (s)M(ds)\right\} .
\end{equation*}%
Substituting the random mixture representation of $\lambda $, we obtain 
\begin{equation*}
{\ \mathcal{L}}_{N\mid \Lambda }(f)=\exp \Bigg\{-\int_{E}\left(
1-e^{-f(s)}\right) \sum_{j=1}^{K}w_{j}g\left( \mathbf{X}(s)^{\mathsf{T}}%
\mathbf{\beta }_{j}+Z_{j}(s)\right) M(ds){\Bigg\}.}
\end{equation*}%
This is the conditional Laplace functional of the random mixture GLRMM.

The unconditional Laplace functional is obtained by integrating the
conditional Laplace functional over the distribution of the directing random
measure. For $f\in C_{c}^{+}(E)$, where $C_{c}^{+}(E)$ denotes the space of
nonnegative continuous functions with compact support, define 
\begin{equation*}
\mathcal{L}_{N}(f)=\mathbb{E}\left[ \exp \left\{ -\int_{E}f(s)N(ds)\right\} %
\right] .
\end{equation*}%
By the nesting property of conditional expectation, 
\begin{align*}
\mathcal{L}_{N}(f)& =\mathbb{E}\left[ \mathbb{E}\left[ \exp \left\{
-\int_{E}f(s)N(ds)\right\} \middle|\Lambda \right] \right] \\
& =\mathbb{E}\left[ \exp \left\{ -\int_{E}(1-e^{-f(s)})\lambda
(s)M(ds)\right\} \right] .
\end{align*}%
Substituting the finite mixture representation of the intensity density
gives the following exact expression.

\begin{theorem}[Laplace functional of a random mixture GLRMM]
\label{thm:mixture-glrmm-laplace}

Let $N$ be a random mixture GLRMM satisfying the assumptions stated above.
Then, for every $f\in C_{c}^{+}(E)$, its Laplace functional is 
\begin{equation*}
\mathcal{L}_{N}(f)=\mathbb{E}\Bigg[\exp \Bigg\{-\sum_{j=1}^{K}w_{j}\int_{E}%
\left( 1-e^{-f(s)}\right) g\left( \mathbf{X}(s)^{\mathsf{T}}\mathbf{\beta }%
_{j}+Z_{j}(s)\right) M(ds)\Bigg\}\Bigg].
\end{equation*}
\end{theorem}

\begin{proof}
By the definition of a Cox process, conditionally on $\Lambda $, the random
measure $N$ is a Poisson random measure with intensity measure $\Lambda $.
Consequently, 
\begin{equation*}
\mathcal{L}_{N}(f)=\mathbb{E}\left[ \exp \left\{
-\int_{E}(1-e^{-f(s)})\Lambda (ds)\right\} \right] .
\end{equation*}%
Using the representation 
\begin{equation*}
\Lambda (ds)=\sum_{j=1}^{K}w_{j}g\left( \mathbf{X}(s)^{\mathsf{T}}\mathbf{%
\beta }_{j}+Z_{j}(s)\right) M(ds),
\end{equation*}%
and interchanging the finite sum and the integral, we obtain 
\begin{equation*}
\mathcal{L}_{N}(f)=\mathbb{E}\Bigg[\exp \Bigg\{-\sum_{j=1}^{K}w_{j}%
\int_{E}(1-e^{-f(s)})g\left( \mathbf{X}(s)^{\mathsf{T}}\mathbf{\beta }%
_{j}+Z_{j}(s)\right) M(ds)\Bigg\}\Bigg].
\end{equation*}

Since $f$ has compact support and the directing measure is almost surely
locally finite, the integrals appearing in the exponent are finite almost
surely. The result follows.
\end{proof}

We can obtain a component wise representation as follows. For convenience,
define the component wise functional 
\begin{equation*}
A_{f,g}(\beta _{j},Z_{j})=\int_{E}(1-e^{-f(s)})g\left( \mathbf{X}(s)^{%
\mathsf{T}}\mathbf{\beta }_{j}+Z_{j}(s)\right) M(ds).
\end{equation*}%
The Laplace functional can then be expressed more compactly as 
\begin{equation*}
{\ \mathcal{L}}_{N}(f)=E\left[ \exp \left\{
-\sum_{j=1}^{K}w_{j}A_{f,g}(\beta _{j},Z_{j})\right\} \right] {.}
\end{equation*}%
This representation is particularly useful because it separates the
contribution of each mixture component from the outer expectation over the
joint distribution of the mixture parameters. In particular, it does not
require the component wise functionals to be independent. Writing $p_{k}=%
\mathbb{P}(K=k)$, we may further decompose the Laplace functional as 
\begin{equation*}
{\ \mathcal{L}}_{N}(f)=\sum_{k=0}^{\infty }p_{k}\,E\Bigg[\exp \left\{
-\sum_{j=1}^{k}w_{j}A_{f,g}(\beta _{j},Z_{j})\right\} \Bigm|K=k\Bigg]{.}
\end{equation*}%
The term corresponding to $k=0$ is interpreted as $p_{0}$, since the empty
mixture has zero intensity and therefore contributes one to the conditional
Laplace functional.

\begin{remark}[Log-linear random mixture GLRMM]
An important special case is the log-linear random mixture GLRMM, obtained
by choosing 
\begin{equation*}
g(u)=e^{u}.
\end{equation*}%
The random intensity density becomes 
\begin{equation}
\lambda (s)=\sum_{j=1}^{K}w_{j}\exp \left\{ \mathbf{X}(s)^{\mathsf{T}}%
\mathbf{\beta }_{j}+Z_{j}(s)\right\} .  \label{loglinearint1}
\end{equation}%
Defining 
\begin{equation*}
A_{f}(\beta _{j},Z_{j})=\int_{E}(1-e^{-f(s)})\exp \left\{ \mathbf{X}(s)^{%
\mathsf{T}}\mathbf{\beta }_{j}+Z_{j}(s)\right\} M(ds),
\end{equation*}%
the Laplace functional is consequently 
\begin{equation*}
\mathcal{L}_{N}(f)=\mathbb{E}\Bigg[\exp \Bigg\{-\sum_{j=1}^{K}w_{j}%
\int_{E}(1-e^{-f(s)})\exp \left\{ \mathbf{X}(s)^{\mathsf{T}}\mathbf{\beta }%
_{j}+Z_{j}(s)\right\} M(ds)\Bigg\}\Bigg].
\end{equation*}%
This is the exact Laplace functional of the log-linear random mixture GLRMM.
\end{remark}

\begin{remark}[Conditional Gaussian representation]
Suppose, additionally, that conditional on the mixture parameters and
weights, the random fields $Z_{1},\ldots ,Z_{K}$ have a specified joint
Gaussian distribution. Let 
\begin{equation*}
\mathcal{G}=\sigma (K,w_{1},\ldots ,w_{K},\mathbf{\beta }_{1},\ldots ,%
\mathbf{\beta }_{K}),
\end{equation*}%
denote the sigma-algebra generated by the mixture count, weights, and
regression parameters. For the exponential link, the Laplace functional can
be written as 
\begin{equation*}
\mathcal{L}_{N}(f)=\mathbb{E}\Bigg[\mathbb{E}\Bigg[\exp \Bigg\{%
-\sum_{j=1}^{K}w_{j}\int_{E}(1-e^{-f(s)})e^{\mathbf{X}(s)^{\mathsf{T}}%
\mathbf{\beta }_{j}+Z_{j}(s)}M(ds)\Bigg\}\Biggm|\mathcal{G}\Bigg]\Bigg].
\end{equation*}%
The inner expectation is taken with respect to the conditional joint
Gaussian distribution of the component random fields. Thus, the Laplace
functional is a Gaussian functional expectation followed by an expectation
over the mixture parameters. In general, this Gaussian functional
expectation does not admit a closed form expression. Nevertheless, the
preceding identity is exact and provides a basis for numerical evaluation
using Gaussian process approximations, Monte Carlo integration, or other
computational methods.
\end{remark}

\begin{remark}[Characterization of the point process]
The Laplace functional uniquely determines the distribution of a locally
finite random measure on $E$. Consequently, the expression in Theorem~\ref%
{thm:mixture-glrmm-laplace} characterizes the complete distribution of the
random mixture GLRMM. In particular, two random mixture GLRMMs with the same
Laplace functional for every $f\in C_{c}^{+}(E)$ have the same distribution
as random measures. This provides a useful theoretical foundation for
studying identifiability, distributional properties, and limiting behavior
of random mixture GLRMMs.
\end{remark}

\begin{remark}[Reduction to the ordinary GLRMM]
The ordinary GLRMM is recovered by taking 
\begin{equation*}
K=1,\qquad w_{1}=1.
\end{equation*}%
In this case, we have 
\begin{equation*}
\lambda (s)=g\left( \mathbf{X}(s)^{\mathsf{T}}\mathbf{\beta }%
_{1}+Z_{1}(s)\right) ,
\end{equation*}%
and the Laplace functional reduces to 
\begin{equation*}
{\mathcal{L}}_{N}(f)=E\left[ \exp \left\{ -\int_{E}(1-e^{-f(s)})g\left( 
\mathbf{X}(s)^{\mathsf{T}}\mathbf{\beta }_{1}+Z_{1}(s)\right) M(ds)\right\} %
\right] {.}
\end{equation*}%
Hence, the ordinary GLRMM is a special case of the random mixture GLRMM.
\end{remark}

More generally, the random mixture GLRMM provides a flexible extension in
which the number of components, regression parameters, random fields, and
mixture weights jointly determine the directing random measure. There are
four particularly important aspects of this framework.

\begin{enumerate}
\item The Laplace functional is exact. No independence assumptions are
needed between mixture components. In particular, the expression remains
valid when the weights, regression parameters, and Gaussian fields are
dependent.

\item The mixture structure appears inside the exponential. In general, one
cannot write the unconditional Laplace functional as a product of component
wise Laplace functionals. Such a factorization would require additional
independence assumptions.

\item The Gaussian field expectation is not generally available in closed
form. Even when each $Z_{j}$ is Gaussian, the exponential of an integral of
a log-Gaussian field generally has no elementary Laplace transform.

\item The Laplace functional characterizes the entire point process
distribution. This makes it the natural starting point for deriving
probability generating functionals, moment measures, factorial moment
measures, and distributional properties.
\end{enumerate}

A natural next step in the theoretical development of random mixture GLRMMs,
is to derive the first and second factorial moment measures from this
Laplace functional, retaining arbitrary dependence among the mixture
components. These results provide the foundation for studying
overdispersion, spatial clustering, and dependence induced by the random
mixture, and will be collected next.

\subsection{First and second order moment properties}

\label{sec:moment-properties}Let $N$ be a random mixture GLRMM on a locally
compact, second countable Hausdorff space $E$, with directing random measure 
\begin{equation*}
\Lambda (ds)=\lambda (s)M(ds),
\end{equation*}%
where 
\begin{equation*}
\lambda (s)=\sum_{j=1}^{K}w_{j}g\left( \mathbf{X}(s)^{\mathsf{T}}\mathbf{%
\beta }_{j}+Z_{j}(s)\right) .
\end{equation*}%
Throughout this section, assume that the first and second moments of the
directing random measure are locally finite. Specifically, for every
relatively compact Borel set $B\subseteq E$, assume that 
\begin{equation*}
\mathbb{E}[\Lambda (B)]<\infty
\end{equation*}%
and 
\begin{equation*}
\mathbb{E}[\Lambda (B)^{2}]<\infty .
\end{equation*}%
These assumptions ensure the existence of the first and second moment
measures considered below. Recall that, conditionally on $\Lambda $, 
\begin{equation*}
N\mid \Lambda \sim \func{PRM}(\Lambda ).
\end{equation*}%
We begin by deriving the first moment measure of the random mixture GLRMM.

\begin{definition}[First moment measure]
The first moment measure of $N$ is the measure $\mu$ on $(E,\mathcal{E})$
defined by 
\begin{equation*}
\mu(B)=\mathbb{E}[N(B)], \qquad B\in\mathcal{E}.
\end{equation*}
\end{definition}

\begin{theorem}[First moment measure]
\label{thm:first moment} The first moment measure of a random mixture GLRMM
is equal to the expected directing measure: 
\begin{equation*}
{\ \mu (B)=\mathbb{E}[\Lambda (B)].}
\end{equation*}%
Moreover, $\mu $ is absolutely continuous with respect to $M$, with density 
\begin{equation*}
{\ \rho ^{(1)}(s)=\mathbb{E}[\lambda (s)]=\mathbb{E}\left[
\sum_{j=1}^{K}w_{j}g\left( \mathbf{X}(s)^{\mathsf{T}}\mathbf{\beta }%
_{j}+Z_{j}(s)\right) \right] .}
\end{equation*}%
Consequently, 
\begin{equation*}
{\ \mu (B)=\int_{B}\mathbb{E}\left[ \sum_{j=1}^{K}w_{j}g\left( \mathbf{X}%
(s)^{\mathsf{T}}\mathbf{\beta }_{j}+Z_{j}(s)\right) \right] M(ds).}
\end{equation*}
\end{theorem}

\begin{proof}
By the conditional Poisson property, we have 
\begin{equation*}
\mathbb{E}[N(B)\mid \Lambda ]=\Lambda (B),
\end{equation*}%
and taking expectations and applying the tower property gives 
\begin{equation*}
\mu (B)=\mathbb{E}[N(B)]=\mathbb{E}\left[ \mathbb{E}[N(B)\mid \Lambda ]%
\right] =\mathbb{E}[\Lambda (B)].
\end{equation*}%
By the definition of $\Lambda $, we can write 
\begin{equation*}
\mu (B)=\mathbb{E}\left[ \int_{B}\lambda (s)M(ds)\right] ,
\end{equation*}%
and appealing to Tonelli's theorem yields 
\begin{equation*}
\mu (B)=\int_{B}\mathbb{E}[\lambda (s)]M(ds).
\end{equation*}%
Substituting the mixture representation of $\lambda (s)$ completes the proof.
\end{proof}

Next we note the component wise representation of the mean intensity. For
each component, define 
\begin{equation*}
m_{j}(s)=\mathbb{E}\left[ w_{j}g\left( \mathbf{X}(s)^{\mathsf{T}}\mathbf{%
\beta }_{j}+Z_{j}(s)\right) \right] ,
\end{equation*}%
with the convention that the sum over components is zero when $K=0$. The
first order product density can then be expressed as 
\begin{equation*}
\rho ^{(1)}(s)=\mathbb{E}\left[ \sum_{j=1}^{K}w_{j}g\left( \mathbf{X}(s)^{%
\mathsf{T}}\mathbf{\beta }_{j}+Z_{j}(s)\right) \right] {.}
\end{equation*}%
Importantly, in general, 
\begin{equation*}
m_{j}(s)\neq \mathbb{E}[w_{j}]\,\mathbb{E}\left[ g\left( \mathbf{X}(s)^{%
\mathsf{T}}\mathbf{\beta }_{j}+Z_{j}(s)\right) \right] ,
\end{equation*}%
because the mixture weights, regression parameters, and random fields may be
dependent. Thus, the first moment measure retains the full joint
distribution of the mixture construction.

We next consider the second order properties of the random mixture GLRMM.

\begin{definition}[Second factorial moment measure]
The second factorial moment measure of $N$ is the measure $\alpha ^{(2)}$ on 
$(E^{2},\mathcal{E}\otimes \mathcal{E})$ defined by 
\begin{equation*}
\alpha ^{(2)}(A)=\mathbb{E}\left[ \int_{E^{2}}\mathbf{1}_{A}(s,t)%
\,N^{(2)}(d(s,t))\right] ,
\end{equation*}%
where $N^{(2)}$ is the second factorial product measure. Equivalently, for
nonnegative measurable functions $h$, we have%
\begin{equation*}
\int_{E^{2}}h(s,t)\alpha ^{(2)}(d(s,t))=\mathbb{E}\left[ \sum_{\substack{ %
x,y\in N  \\ x\neq y}}h(x,y)\right] .
\end{equation*}
\end{definition}

\begin{theorem}[Second factorial moment measure]
\label{thm:second-factorial} For a random mixture GLRMM, the second
factorial moment measure is given by 
\begin{equation*}
{\alpha ^{(2)}(B\times C)=\mathbb{E}[\Lambda (B)\Lambda (C)]}
\end{equation*}%
for relatively compact Borel sets $B,C\subseteq E$. Furthermore, $\alpha
^{(2)}$ is absolutely continuous with respect to $M\otimes M$, with density 
\begin{equation*}
\rho ^{(2)}(s,t)=\mathbb{E}\Bigg[\sum_{j=1}^{K}\sum_{\ell
=1}^{K}w_{j}w_{\ell }g\left( \mathbf{X}(s)^{\mathsf{T}}\mathbf{\beta }%
_{j}+Z_{j}(s)\right) g\left( \mathbf{X}(t)^{\mathsf{T}}\mathbf{\beta }_{\ell
}+Z_{\ell }(t)\right) \Bigg].
\end{equation*}%
Consequently, 
\begin{equation*}
\alpha ^{(2)}(ds,dt)=\rho ^{(2)}(s,t)M(ds)M(dt).
\end{equation*}
\end{theorem}

\begin{proof}
Conditionally on $\Lambda $, $N$ is a Poisson random measure. A fundamental
property of Poisson random measures is that their second factorial moment
measure is 
\begin{equation*}
\Lambda \otimes \Lambda .
\end{equation*}%
Therefore, we can write%
\begin{equation*}
\alpha ^{(2)}(B\times C)=\mathbb{E}[\Lambda (B)\Lambda (C)].
\end{equation*}%
Using the representation of the directing measure, we obtain 
\begin{equation*}
\Lambda (B)\Lambda (C)=\int_{B}\int_{C}\lambda (s)\lambda (t)M(ds)M(dt).
\end{equation*}%
Taking expectations and applying Tonelli's theorem gives 
\begin{equation*}
\alpha ^{(2)}(B\times C)=\int_{B}\int_{C}\mathbb{E}[\lambda (s)\lambda
(t)]M(ds)M(dt),
\end{equation*}%
and thus 
\begin{equation*}
\rho ^{(2)}(s,t)=\mathbb{E}[\lambda (s)\lambda (t)].
\end{equation*}%
Finally, substituting the finite mixture representation of each intensity
density gives the stated result.
\end{proof}

We collect the decomposition of the second order product density next. The
second order product density can be expanded into contributions from
individual mixture components. Specifically, 
\begin{align*}
\rho ^{(2)}(s,t)=\mathbb{E}\Bigg[& \sum_{j=1}^{K}w_{j}^{2}g\left( \mathbf{X}%
(s)^{\mathsf{T}}\mathbf{\beta }_{j}+Z_{j}(s)\right) g\left( \mathbf{X}(t)^{%
\mathsf{T}}\mathbf{\beta }_{j}+Z_{j}(t)\right) \\
& +\sum_{\substack{ j,\ell =1  \\ j\neq \ell }}^{K}w_{j}w_{\ell }g\left( 
\mathbf{X}(s)^{\mathsf{T}}\mathbf{\beta }_{j}+Z_{j}(s)\right) g\left( 
\mathbf{X}(t)^{\mathsf{T}}\mathbf{\beta }_{\ell }+Z_{\ell }(t)\right) \Bigg].
\end{align*}%
The first sum represents the contribution from pairs of points associated
with the same mixture component, whereas the second sum represents
contributions involving different mixture components. These contributions
are generally dependent because the mixture weights, regression parameters,
and random fields may be dependent.

We now derive the covariance structure of the observed random measure.

\begin{definition}[Covariance measure]
The covariance measure of $N$ is the signed measure $\func{Cov}_N$ defined,
for relatively compact Borel sets $B,C\subseteq E$, by 
\begin{equation*}
\func{Cov}_N(B,C) = \func{Cov}(N(B),N(C)).
\end{equation*}
\end{definition}

\begin{theorem}[Covariance measure]
\label{thm:covariance-measure} For a random mixture GLRMM, 
\begin{equation*}
{\ \func{Cov}(N(B),N(C))=\mathbb{E}[\Lambda (B\cap C)]+\func{Cov}(\Lambda
(B),\Lambda (C)),}
\end{equation*}%
or equivalently, we can write%
\begin{equation*}
\func{Cov}(N(B),N(C))=\int_{B\cap C}\rho ^{(1)}(s)M(ds)+\int_{B}\int_{C}%
\left[ \rho ^{(2)}(s,t)-\rho ^{(1)}(s)\rho ^{(1)}(t)\right] M(ds)M(dt).
\end{equation*}
\end{theorem}

\begin{proof}
By the law of total covariance, 
\begin{equation*}
\func{Cov}(N(B),N(C))=\mathbb{E}\left[ \func{Cov}(N(B),N(C)\mid \Lambda )%
\right] +\func{Cov}\left( \mathbb{E}[N(B)\mid \Lambda ],\mathbb{E}[N(C)\mid
\Lambda ]\right) .
\end{equation*}%
Since $N$ is conditionally a Poisson random measure, we have 
\begin{equation*}
\func{Cov}(N(B),N(C)\mid \Lambda )=\Lambda (B\cap C).
\end{equation*}%
Furthermore, 
\begin{equation*}
\mathbb{E}[N(B)\mid \Lambda ]=\Lambda (B),
\end{equation*}%
and similarly for $C$. Consequently, we can write%
\begin{equation*}
\func{Cov}(N(B),N(C))=\mathbb{E}[\Lambda (B\cap C)]+\func{Cov}(\Lambda
(B),\Lambda (C)).
\end{equation*}%
Expanding the covariance of the directing random measure using its density
representation gives the second expression.
\end{proof}

Now define the second order covariance density 
\begin{equation*}
c(s,t)=\rho ^{(2)}(s,t)-\rho ^{(1)}(s)\rho ^{(1)}(t).
\end{equation*}%
Then the covariance measure admits the decomposition 
\begin{equation*}
\func{Cov}(N(B),N(C))=\int_{B\cap C}\rho
^{(1)}(s)M(ds)+\int_{B}\int_{C}c(s,t)M(ds)M(dt).
\end{equation*}%
The first term is the Poisson contribution, which is concentrated on the
diagonal $s=t$, whereas the second term describes the dependence induced by
the random directing measure. When $\rho ^{(1)}(s)>0$, the pair correlation
function is defined by 
\begin{equation*}
\ g_{N}(s,t)=\frac{\rho ^{(2)}(s,t)}{\rho ^{(1)}(s)\rho ^{(1)}(t)},
\end{equation*}%
or equivalently, we have%
\begin{equation*}
\ g_{N}(s,t)=1+\frac{c(s,t)}{\rho ^{(1)}(s)\rho ^{(1)}(t)}.
\end{equation*}%
For distinct locations $s\neq t$, the pair correlation function measures the
relative strength of second order interaction compared with the product of
the first order intensities. In particular:

\begin{itemize}
\item $g_N(s,t)>1$ indicates positive second order dependence;

\item $g_N(s,t)=1$ indicates second order uncorrelatedness;

\item $g_N(s,t)<1$ indicates negative second order dependence.
\end{itemize}

For a Cox process, the covariance density $c(s,t)$ is nonnegative wherever
it is defined, because 
\begin{equation*}
c(s,t)=\func{Cov}(\lambda (s),\lambda (t)).
\end{equation*}%
Hence, we have 
\begin{equation*}
g_{N}(s,t)\geq 1,
\end{equation*}%
for $M\otimes M$-almost every pair of locations for which the pair
correlation function is defined.

\begin{remark}[Specialization to the exponential link]
Consider the log-linear random mixture GLRMM, obtained by choosing $%
g(u)=e^{u}.$ The random intensity density assumes the form (\ref%
{loglinearint1}), such that the first order product density is 
\begin{equation*}
\ \rho ^{(1)}(s)=E\left[ \sum_{j=1}^{K}w_{j}e^{\mathbf{X}(s)^{\mathsf{T}}%
\mathbf{\beta }_{j}+Z_{j}(s)}\right] .
\end{equation*}%
The second order product density is 
\begin{equation*}
\rho ^{(2)}(s,t)=\mathbb{E}\Bigg[\sum_{j=1}^{K}\sum_{\ell
=1}^{K}w_{j}w_{\ell }\exp \Big\{\mathbf{X}(s)^{\mathsf{T}}\mathbf{\beta }%
_{j}+\mathbf{X}(t)^{\mathsf{T}}\mathbf{\beta }_{\ell }+Z_{j}(s)+Z_{\ell }(t)%
\Big\}\Bigg],
\end{equation*}%
and therefore, the covariance density is 
\begin{align*}
c(s,t)={}& \mathbb{E}\Bigg[\sum_{j=1}^{K}\sum_{\ell =1}^{K}w_{j}w_{\ell }e^{%
\mathbf{X}(s)^{\mathsf{T}}\mathbf{\beta }_{j}+\mathbf{X}(t)^{\mathsf{T}}%
\mathbf{\beta }_{\ell }+Z_{j}(s)+Z_{\ell }(t)}\Bigg] \\
& -\mathbb{E}\Bigg[\sum_{j=1}^{K}w_{j}e^{\mathbf{X}(s)^{\mathsf{T}}\mathbf{%
\beta }_{j}+Z_{j}(s)}\Bigg]\mathbb{E}\Bigg[\sum_{\ell =1}^{K}w_{\ell }e^{%
\mathbf{X}(t)^{\mathsf{T}}\mathbf{\beta }_{\ell }+Z_{\ell }(t)}\Bigg].
\end{align*}%
These expressions are exact and do not require independence among the
mixture components.
\end{remark}

\begin{remark}[Gaussian component fields]
Suppose, additionally, that conditional on the mixture parameters and
weights, the component random fields are jointly Gaussian. Let 
\begin{equation*}
\mathcal{G}=\sigma (K,w_{1},\ldots ,w_{K},\mathbf{\beta }_{1},\ldots ,%
\mathbf{\beta }_{K}).
\end{equation*}%
Write 
\begin{equation*}
m_{j}(s)=\mathbf{X}(s)^{\mathsf{T}}\mathbf{\beta }_{j}+\mathbb{E}%
[Z_{j}(s)\mid \mathcal{G}]
\end{equation*}%
and 
\begin{equation*}
C_{j\ell }(s,t)=\func{Cov}\left( Z_{j}(s),Z_{\ell }(t)\mid \mathcal{G}%
\right) .
\end{equation*}%
The conditional Gaussian exponential moment identity gives 
\begin{align*}
& \mathbb{E}\left[ e^{\mathbf{X}(s)^{\mathsf{T}}\mathbf{\beta }_{j}+\mathbf{X%
}(t)^{\mathsf{T}}\mathbf{\beta }_{\ell }+Z_{j}(s)+Z_{\ell }(t)}\middle|%
\mathcal{G}\right] \\
& \qquad =\exp \left\{ m_{j}(s)+m_{\ell }(t)+\frac{1}{2}C_{jj}(s,s)+\frac{1}{%
2}C_{\ell \ell }(t,t)+C_{j\ell }(s,t)\right\} .
\end{align*}%
Consequently, the first order product density has the representation 
\begin{equation*}
\ \rho ^{(1)}(s)=E\left[ \sum_{j=1}^{K}w_{j}\exp \left\{ m_{j}(s)+\frac{1}{2}%
C_{jj}(s,s)\right\} \right] .
\end{equation*}%
Similarly, the second order product density is 
\begin{eqnarray*}
\rho ^{(2)}(s,t) &=&\mathbb{E}\Bigg[\sum_{j=1}^{K}\sum_{\ell
=1}^{K}w_{j}w_{\ell }\exp \Big\{m_{j}(s)+m_{\ell }(t)+\frac{1}{2}C_{jj}(s,s)+%
\frac{1}{2}C_{\ell \ell }(t,t) \\
&&+C_{j\ell }(s,t)\Big\}\Bigg].
\end{eqnarray*}%
The outer expectations are taken over the joint distribution of the mixture
count, weights, and regression parameters. These expressions remain valid
when the component Gaussian fields are dependent, provided their conditional
joint Gaussian distribution is specified.
\end{remark}

\begin{remark}[Reduction to the ordinary GLRMM]
The ordinary GLRMM is obtained by taking 
\begin{equation*}
K=1,\qquad w_{1}=1.
\end{equation*}%
For the exponential link, suppose that 
\begin{equation*}
Z_{1}=Z\sim \mathcal{GP}(0,C_{\theta }).
\end{equation*}%
The first order product density reduces to 
\begin{equation*}
\rho ^{(1)}(s)=\exp \left\{ \mathbf{X}(s)^{\mathsf{T}}\mathbf{\beta }+\frac{1%
}{2}C_{\theta }(s,s)\right\} .
\end{equation*}%
The second order product density becomes 
\begin{equation*}
\rho ^{(2)}(s,t)=\exp \Big\{\mathbf{X}(s)^{\mathsf{T}}\mathbf{\beta }+%
\mathbf{X}(t)^{\mathsf{T}}\mathbf{\beta }+\frac{1}{2}C_{\theta }(s,s)+\frac{1%
}{2}C_{\theta }(t,t)+C_{\theta }(s,t)\Big\}.
\end{equation*}%
Therefore, the pair correlation function is 
\begin{equation*}
g_{N}(s,t)=\exp \{C_{\theta }(s,t)\}.
\end{equation*}%
This is the familiar pair correlation function of a log-Gaussian Cox
process. Thus, the random mixture GLRMM extends the ordinary log-Gaussian
Cox process by allowing multiple dependent regression and spatial random
effect components, together with random mixture weights and a random number
of components.
\end{remark}

\section{An explicit motivating example of a GLRMM}

\label{sec:motivatingex}A particularly useful example of a generalized
linear random measure model (GLRMM) is the modeling of spatially varying
event rates, such as the occurrence of disease cases across a geographical
region. This example illustrates how an ordinary linear regression predictor
can be incorporated into a random intensity measure, with an additional
spatial random effect accounting for unobserved spatial heterogeneity. The
example uses a log link and a Poisson random measure, making it a spatial
extension of a Poisson log-linear regression model.

The problem can be formulated as follows: Suppose that we want to model the
spatial distribution of disease cases over a geographical region $E\subset 
\mathbb{R}^{2}$. For example, let $E$ represent a county or a collection of
neighboring counties. Each observed disease case is represented by its
geographical location $s\in E$. Let $N(B)$ denote the number of disease
cases occurring in a Borel subset $B\subseteq E$. We are interested in
explaining spatial variation in disease incidence using covariates such as:

\begin{itemize}
\item $x_1(s)$: local air pollution concentration;

\item $x_2(s)$: population density;

\item $x_3(s)$: proportion of the population aged 65 or older.
\end{itemize}

The objective is to model the expected number of disease cases in any
geographical region $B$, while accounting for spatial dependence and
unobserved risk factors.

\subsection{Covariate space and reference measure}

Let $E$ be a compact geographical region, equipped with its Borel $\sigma $%
-algebra $\mathcal{E}$. Let $M$ denote the population measure on $E$. For
example, $M(B)$ may represent the population at risk within a geographical
region $B$. Assume that $M$ is a finite, nonnegative Borel measure, and
define the covariate vector 
\begin{equation*}
\mathbf{X}(s)=\left( 1,x_{1}(s),x_{2}(s),x_{3}(s)\right) ^{\mathsf{T}%
},\qquad s\in E,
\end{equation*}%
where the first component is an intercept. The regression coefficient vector
is 
\begin{equation*}
\mathbf{\beta }=\left( \beta _{0},\beta _{1},\beta _{2},\beta _{3}\right) ^{%
\mathsf{T}}\in \mathbb{R}^{4}.
\end{equation*}%
The deterministic part of the linear predictor is therefore 
\begin{equation*}
\mathbf{X}(s)^{\mathsf{T}}\mathbf{\beta }=\beta _{0}+\beta
_{1}x_{1}(s)+\beta _{2}x_{2}(s)+\beta _{3}x_{3}(s).
\end{equation*}%
To account for spatial dependence and unobserved spatial heterogeneity,
introduce a real-valued Gaussian random field 
\begin{equation*}
Z=\{Z(s):s\in E\}.
\end{equation*}%
For example, assume that $Z$ is a zero mean Gaussian process with Mat\'{e}rn
covariance function: 
\begin{equation*}
Z\sim \mathcal{GP}(0,C_{\theta }),
\end{equation*}%
where 
\begin{equation*}
\func{Cov}(Z(s),Z(t))=C_{\theta }(s,t).
\end{equation*}%
The covariance function may be parameterized by a variance parameter $\sigma
^{2}$, a spatial range parameter $\rho $, and a smoothness parameter $\kappa 
$. The complete linear predictor is 
\begin{equation*}
{\ }\eta (s)={\mathbf{X}}(s){^{\mathsf{T}}\mathbf{\beta }}+Z(s),
\end{equation*}%
or equivalently, we have%
\begin{equation*}
\eta (s)=\beta _{0}+\beta _{1}x_{1}(s)+\beta _{2}x_{2}(s)+\beta
_{3}x_{3}(s)+Z(s).
\end{equation*}%
The regression coefficients describe systematic relationships between
disease incidence and the observed covariates, whereas $Z(s)$ accounts for
spatial variation that cannot be explained by those covariates.

We choose the exponential link function 
\begin{equation*}
g(u)=\exp (u),\qquad u\in \mathbb{R},
\end{equation*}%
which is the canonical log-link specification for a Poisson intensity model.
The random intensity density with respect to the population measure $M$ is
then 
\begin{equation*}
\lambda (s)=g(\eta (s))=\exp \{\eta (s)\}=\exp \left\{ \beta _{0}+\beta
_{1}x_{1}(s)+\beta _{2}x_{2}(s)+\beta _{3}x_{3}(s)+Z(s)\right\} .
\end{equation*}%
Consequently, the random intensity measure is given by 
\begin{equation*}
\Lambda (B)=\int_{B}\exp \left\{ \mathbf{X}(s)^{\mathsf{T}}\mathbf{\beta }%
+Z(s)\right\} M(ds).
\end{equation*}%
Notice that $\lambda (s)$ is the random incidence intensity per unit of the
reference measure $M$. If $M$ is the population measure, it is the incidence
intensity per person at risk.

We assume that, conditionally on the Gaussian random field $Z$, the
observation measure $N$ is a Poisson random measure with intensity measure $%
\Lambda $. Thus, for every Borel set $B\subseteq E$, 
\begin{equation*}
N(B)\mid Z\sim \func{Poisson}\bigl(\Lambda (B)\bigr).
\end{equation*}%
In particular, we have%
\begin{equation*}
N(B)\mid Z\sim \func{Poisson}\left( \int_{B}\exp \{\mathbf{X}(s)^{\mathsf{T}}%
\mathbf{\beta }+Z(s)\}M(ds)\right) ,
\end{equation*}%
and furthermore, if $B_{1},\ldots ,B_{m}$ are pairwise disjoint Borel sets,
then 
\begin{equation*}
N(B_{1}),\ldots ,N(B_{m})\mid Z
\end{equation*}%
are conditionally independent. This completes the GLRMM specification.

\subsection{Numerical illustration}

Suppose that the covariates have been standardized and that the regression
coefficients are 
\begin{equation*}
\mathbf{\beta }=\left( -7.0,0.30,0.20,0.50\right) ^{\mathsf{T}}.
\end{equation*}%
Consider a geographical location $s$ with covariate values 
\begin{equation*}
x_{1}(s)=1,\qquad x_{2}(s)=0.5,\qquad x_{3}(s)=0.2,
\end{equation*}%
and suppose that the realization of the spatial random effect at this
location is 
\begin{equation*}
Z(s)=0.1.
\end{equation*}%
The linear predictor is 
\begin{equation*}
\eta (s)=-7.0+0.30(1)+0.20(0.5)+0.50(0.2)+0.1=-6.33.
\end{equation*}%
Therefore, the corresponding intensity density is 
\begin{equation*}
\lambda (s)=\exp (-6.33)\approx 0.00178,
\end{equation*}%
and thus, the estimated local incidence intensity is approximately $0.00178$
cases per person at risk over the specified observation period, conditional
on the realization of the spatial random effect.

Now suppose a geographical region $B$ contains 10,000 people and, for
simplicity, the intensity density is approximately constant throughout that
region. Then 
\begin{equation*}
\Lambda (B)\approx 10,000(0.00178)=17.8,
\end{equation*}%
and thus, we have 
\begin{equation*}
N(B)\mid Z\sim \func{Poisson}(17.8).
\end{equation*}%
The conditional expected number of disease cases is therefore 
\begin{equation*}
\mathbb{E}[N(B)\mid Z]=17.8,
\end{equation*}%
with conditional variance%
\begin{equation*}
\func{Var}(N(B)\mid Z)=17.8.
\end{equation*}%
The important distinction is that the intensity measure itself is random
because it depends on the Gaussian random field $Z$.

\subsection{Marginal properties of the model}

The GLRMM also has interesting properties after integrating out the random
field. Since $Z(s)$ is Gaussian with mean zero and variance $\sigma ^{2}$,
we have%
\begin{equation*}
\mathbb{E}[\exp \{Z(s)\}]=\exp \left( \frac{\sigma ^{2}}{2}\right) .
\end{equation*}%
It follows that the marginal expected intensity density is 
\begin{equation*}
{\mathbb{E}[\lambda (s)]=\exp \left\{ \mathbf{X}(s)^{\mathsf{T}}\mathbf{%
\beta }+\frac{\sigma ^{2}}{2}\right\} .}
\end{equation*}%
Hence, the marginal expected number of disease cases in a Borel set $B$ is 
\begin{equation*}
E[N(B)]=\int_{B}\exp \left\{ \mathbf{X}(s)^{\mathsf{T}}\mathbf{\beta }+\frac{%
\sigma ^{2}}{2}\right\} M(ds).
\end{equation*}%
Moreover, for two disjoint Borel sets $B,C\subseteq E$, the covariance
between their observed case counts is 
\begin{equation*}
\func{Cov}(N(B),N(C))=\int_{B}\int_{C}\exp \left\{ \mathbf{X}(s)^{\mathsf{T}}%
\mathbf{\beta }+\mathbf{X}(t)^{\mathsf{T}}\mathbf{\beta }+\sigma
^{2}\right\} \times \left[ \exp \{C_{\theta }(s,t)\}-1\right] M(ds)M(dt).
\end{equation*}%
This expression shows how spatial dependence in the Gaussian random field
induces dependence between disease counts in disjoint geographical regions,
even though the counts are conditionally independent given the random
intensity measure.

\subsection{Verification of the GLRMM assumptions}

To ensure that this example satisfies the GLRMM definition rigorously,
impose the following assumptions:

\begin{enumerate}
\item $E$ is a compact subset of $\mathbb{R}^{2}$, equipped with its Borel $%
\sigma $-algebra. It is therefore locally compact, second countable, and
Hausdorff.

\item $M$ is a finite, nonnegative Borel measure on $E$.

\item The covariate functions $x_{1},x_{2},x_{3}$ are bounded and measurable.

\item $Z$ is a jointly measurable Gaussian random field with continuous
sample paths.

\item The regression coefficient vector $\mathbf{\beta }$ is finite.
\end{enumerate}

Under these assumptions, $\eta (s)$ and $\lambda (s)$ are jointly
measurable. Furthermore, continuity of the sample paths and compactness of $%
E $ imply that $\lambda $ is bounded almost surely on $E$. Since $M(E)$ is
finite, we have 
\begin{equation*}
\int_{E}\lambda (s)M(ds)<\infty \qquad \text{almost surely},
\end{equation*}%
and thus, the resulting Cox process is almost surely finite on $E$, and in
particular, locally finite.

\subsection{Complete model specification}

The entire model can be summarized as follows: 
\begin{align*}
E& \subseteq \mathbb{R}^{2},\text{ }\mathbf{X}%
(s)=(1,x_{1}(s),x_{2}(s),x_{3}(s))^{\mathsf{T}},\text{ }\mathbf{\beta }%
=(\beta _{0},\beta _{1},\beta _{2},\beta _{3})^{\mathsf{T}}, \\
Z& \sim \mathcal{GP}(0,C_{\theta }),\text{ }\eta (s)=\mathbf{X}(s)^{\mathsf{T%
}}\mathbf{\beta }+Z(s),\text{ }g(u)=\exp (u),\text{ }\lambda (s)=\exp \{\eta
(s)\}, \\
\Lambda (B)& =\int_{B}\lambda (s)M(ds),\text{ and} \\
N& \mid \Lambda \sim \func{PRM}(\Lambda ).
\end{align*}%
This is a log-Gaussian Cox process with a spatially varying linear
regression component. It is a special case of the GLRMM definition, obtained
by choosing an exponential link function and a Gaussian random field for the
random effect.

This specification corresponds to a spatial log-Gaussian Cox process with
covariate dependent intensity and a Gaussian random effect. Such models have
been extensively studied in the spatial point process literature; see, for
example, \cite{Moller1998,Diggle2013}. Their application to spatially
aggregated disease incidence data, including the incorporation of spatial
risk factors, is discussed by \cite{Li2012}.

\subsection{Extension to a random mixture GLRMM}

The same disease incidence example can be extended by allowing several
latent risk regimes or population subgroups. For example, suppose that the
disease incidence intensity is generated by a random number $K$ of latent
components. Then 
\begin{equation*}
\lambda (s)=\sum_{j=1}^{K}w_{j}\exp \left\{ \mathbf{X}(s)^{\mathsf{T}}%
\mathbf{\beta }_{j}+Z_{j}(s)\right\} .
\end{equation*}%
The corresponding directing measure becomes 
\begin{equation*}
\Lambda (B)=\int_{B}\sum_{j=1}^{K}w_{j}\exp \left\{ \mathbf{X}(s)^{\mathsf{T}%
}\mathbf{\beta }_{j}+Z_{j}(s)\right\} M(ds).
\end{equation*}%
Conditional on this directing measure, we have 
\begin{equation*}
N\mid \Lambda \sim \func{PRM}(\Lambda ).
\end{equation*}%
This extension allows the model to represent heterogeneous spatial risk
patterns that cannot necessarily be captured by a single regression
coefficient vector and a single Gaussian random field. In particular, it
allows the number of latent components, their regression coefficients, their
spatial random fields, and their mixture weights to be random. The ordinary
GLRMM is recovered as the special case $K=1$ and $w_{1}=1$.

\section{Classical statistical models as special cases of random mixture
GLRMMs}

\label{sec:classical-models}The random mixture GLRMM provides a flexible
framework that encompasses several classical regression models, generalized
linear models, and mixed effects models. Its generality arises from the
flexibility of the covariate structure, link function, random effects,
number of mixture components, and distribution of the mixture parameters.

In this section, we demonstrate how several well known statistical models
can be recovered as special cases of the random mixture GLRMM. Throughout,
we consider a random intensity density of the form 
\begin{equation*}
\lambda (s)=\sum_{j=1}^{K}w_{j}g\left( X(s)^{\mathsf{T}}\beta
_{j}+Z_{j}(s)\right) ,\qquad s\in E,
\end{equation*}%
with directing random measure 
\begin{equation*}
\Lambda (ds)=\lambda (s)M(ds),
\end{equation*}%
and conditional observation model 
\begin{equation*}
N\mid \Lambda \sim \func{PRM}(\Lambda ).
\end{equation*}%
Unless otherwise stated, all models are assumed to satisfy the measurability
and local finiteness conditions imposed in the definition of the random
mixture GLRMM.

\subsection{Poisson regression}

Consider a classical Poisson regression model with observations $%
Y_{1},\ldots ,Y_{n}$ satisfying 
\begin{equation*}
Y_{i}\sim \func{Poisson}(\mu _{i}),\qquad i=1,\ldots ,n,
\end{equation*}%
independently, with 
\begin{equation*}
\log (\mu _{i})=\mathbf{x}_{i}^{\mathsf{T}}\mathbf{\beta }+\log (e_{i}),
\end{equation*}%
where $\mathbf{x}_{i}\in \mathbb{R}^{p}$ is a covariate vector, $\mathbf{%
\beta }\in \mathbb{R}^{p}$ is the regression coefficient vector, and $%
e_{i}>0 $ is a known exposure. To express this model as a random mixture
GLRMM, let $E=\{1,\ldots ,n\},$ equipped with the discrete topology and its
power set $\sigma $-algebra. This is a locally compact, second countable
Hausdorff space. Let $M$ be the finite measure defined by 
\begin{equation*}
M(\{i\})=e_{i},\qquad i=1,\ldots ,n,
\end{equation*}%
define the covariate function 
\begin{equation*}
\mathbf{X}(i)=\mathbf{x}_{i},
\end{equation*}%
and choose the exponential link 
\begin{equation*}
g(u)=e^{u}.
\end{equation*}%
Take 
\begin{equation*}
K=1,\qquad w_{1}=1,\qquad Z_{1}(i)=0.
\end{equation*}%
The random mixture intensity density reduces to 
\begin{equation*}
\lambda (i)=\exp (\mathbf{x}_{i}^{\mathsf{T}}\mathbf{\beta }),
\end{equation*}%
and consequently, we have%
\begin{equation*}
\Lambda (\{i\})=\int_{\{i\}}\lambda (s)M(ds)=e_{i}\exp (\mathbf{x}_{i}^{%
\mathsf{T}}\mathbf{\beta }).
\end{equation*}%
Since the observation measure is conditionally Poisson, this gives 
\begin{equation*}
N(\{i\})\sim \func{Poisson}\left( e_{i}\exp (\mathbf{x}_{i}^{\mathsf{T}}%
\mathbf{\beta })\right) .
\end{equation*}%
Defining 
\begin{equation*}
Y_{i}=N(\{i\}),
\end{equation*}%
we recover exactly the classical Poisson regression model: 
\begin{equation*}
Y_{i}\sim \func{Poisson}\left( e_{i}\exp (\mathbf{x}_{i}^{\mathsf{T}}\mathbf{%
\beta })\right) ,\qquad i=1,\ldots ,n.
\end{equation*}%
The independence of the observations follows from the conditional
independence of Poisson counts on disjoint sets. In this special case, the
directing measure is deterministic, so the resulting Cox process reduces to
an ordinary Poisson random measure. Thus, classical Poisson regression is a
special case of the random mixture GLRMM with a single component, unit
weight, and no random effects.

\subsection{Poisson log-linear models}

A Poisson log-linear model is another direct special case of the random
mixture GLRMM. Let $E=\{1,\ldots ,n\}$ and let $M$ be a nonnegative measure
satisfying 
\begin{equation*}
M(\{i\})=e_{i},
\end{equation*}%
where $e_{i}$ denotes a known exposure or normalizing factor. Suppose that
the expected count at location $i$ is modeled as 
\begin{equation*}
\log (\mu _{i})=\beta _{0}+\sum_{r=1}^{p}\beta _{r}x_{ir}.
\end{equation*}%
Define 
\begin{equation*}
\mathbf{X}(i)=(1,x_{i1},\ldots ,x_{ip})^{\mathsf{T}},
\end{equation*}%
and 
\begin{equation*}
\mathbf{\beta }=(\beta _{0},\beta _{1},\ldots ,\beta _{p})^{\mathsf{T}}.
\end{equation*}%
Choosing 
\begin{equation*}
g(u)=e^{u},\qquad K=1,\qquad w_{1}=1,\qquad Z_{1}=0,
\end{equation*}%
gives 
\begin{equation*}
\lambda (i)=\exp (\mathbf{X}(i)^{\mathsf{T}}\mathbf{\beta }).
\end{equation*}%
Therefore, we have%
\begin{equation*}
\Lambda (\{i\})=e_{i}\exp (\mathbf{X}(i)^{\mathsf{T}}\mathbf{\beta }),
\end{equation*}%
and 
\begin{equation*}
N(\{i\})\sim \func{Poisson}\left( e_{i}\exp (\mathbf{X}(i)^{\mathsf{T}}%
\mathbf{\beta })\right) .
\end{equation*}%
This formulation includes Poisson log-linear models for contingency tables,
event counts, and aggregated incidence data. In particular, the usual
log-linear model without exposure offsets is recovered by taking $e_{i}=1,$ $%
i=1,\ldots ,n.$

\subsection{Poisson mixed effects models}

We next consider a Poisson generalized linear mixed effects model (GLMM).
Suppose observations are collected from $G$ groups, with $n_{g}$
observations in group $g$. Let $Y_{gi}$ denote the count observed for
observation $i$ in group $g$. A standard Poisson random intercept model is 
\begin{equation*}
Y_{gi}\mid b_{g}\sim \func{Poisson}(\mu _{gi}),
\end{equation*}%
where 
\begin{equation*}
\log (\mu _{gi})=\mathbf{x}_{gi}^{\mathsf{T}}\mathbf{\beta }+b_{g},
\end{equation*}%
and 
\begin{equation*}
b_{g}\overset{\mathrm{iid}}{\sim }N(0,\tau ^{2}).
\end{equation*}%
To recover this model, define the finite discrete space 
\begin{equation*}
E=\{(g,i):g=1,\ldots ,G,\;i=1,\ldots ,n_{g}\}.
\end{equation*}%
Let $M$ be the counting measure on $E$, so that 
\begin{equation*}
M(\{(g,i)\})=1,
\end{equation*}%
define 
\begin{equation*}
\mathbf{X}(g,i)=\mathbf{x}_{gi},
\end{equation*}%
and the random field 
\begin{equation*}
Z(g,i)=b_{g}.
\end{equation*}%
Choose the exponential link 
\begin{equation*}
g(u)=e^{u}.
\end{equation*}%
Taking 
\begin{equation*}
K=1,\qquad w_{1}=1,
\end{equation*}%
and setting 
\begin{equation*}
\beta _{1}=\beta ,\qquad Z_{1}=Z,
\end{equation*}%
the intensity density becomes 
\begin{equation*}
\lambda (g,i)=\exp (\mathbf{x}_{gi}^{\mathsf{T}}\mathbf{\beta }+b_{g}).
\end{equation*}%
Consequently, we have 
\begin{equation*}
\Lambda (\{(g,i)\})=\exp (\mathbf{x}_{gi}^{\mathsf{T}}\mathbf{\beta }+b_{g}),
\end{equation*}%
and the conditional observation model is 
\begin{equation*}
Y_{gi}\mid b_{g}\sim \func{Poisson}\left( \exp (\mathbf{x}_{gi}^{\mathsf{T}}%
\mathbf{\beta }+b_{g})\right) .
\end{equation*}%
The Gaussian random intercept model is recovered by specifying the joint
distribution of the random field through 
\begin{equation*}
\func{Cov}(Z(g,i),Z(h,k))=%
\begin{cases}
\tau ^{2}, & g=h, \\ 
0, & g\neq h.%
\end{cases}%
\end{equation*}%
Thus, the classical Poisson random intercept GLMM is a special case of the
random mixture GLRMM.

\subsection{Random intercept and random slope models}

The random mixture GLRMM also accommodates random intercept and random slope
models. Consider the Poisson mixed effects model 
\begin{equation*}
Y_{gi}\mid b_{g}\sim \func{Poisson}(\mu _{gi}),
\end{equation*}%
with 
\begin{equation*}
\log (\mu _{gi})=\beta _{0}+\beta _{1}x_{gi}+b_{0g}+b_{1g}x_{gi},
\end{equation*}%
where 
\begin{equation*}
\begin{pmatrix}
b_{0g} \\ 
b_{1g}%
\end{pmatrix}%
\overset{\mathrm{iid}}{\sim }N_{2}(\mathbf{0},\mathbf{\Sigma }),
\end{equation*}%
and 
\begin{equation*}
\mathbf{\Sigma }=%
\begin{pmatrix}
\sigma _{0}^{2} & \sigma _{01} \\ 
\sigma _{01} & \sigma _{1}^{2}%
\end{pmatrix}%
.
\end{equation*}%
Define the fixed effects covariate vector 
\begin{equation*}
\mathbf{X}(g,i)=%
\begin{pmatrix}
1 \\ 
x_{gi}%
\end{pmatrix}%
,\qquad \mathbf{\beta }=%
\begin{pmatrix}
\beta _{0} \\ 
\beta _{1}%
\end{pmatrix}%
.
\end{equation*}%
Let the random field be 
\begin{equation*}
Z(g,i)=b_{0g}+b_{1g}x_{gi}.
\end{equation*}%
Then we have%
\begin{equation*}
\eta (g,i)=\mathbf{X}(g,i)^{\mathsf{T}}\mathbf{\beta }+Z(g,i),
\end{equation*}%
such that choosing 
\begin{equation*}
K=1,\qquad w_{1}=1,\qquad g(u)=e^{u},
\end{equation*}%
gives 
\begin{equation*}
\lambda (g,i)=\exp \left\{ \beta _{0}+\beta
_{1}x_{gi}+b_{0g}+b_{1g}x_{gi}\right\} .
\end{equation*}%
As a result, we have 
\begin{equation*}
Y_{gi}\mid b_{0g},b_{1g}\sim \func{Poisson}\left( e^{\beta _{0}+\beta
_{1}x_{gi}+b_{0g}+b_{1g}x_{gi}}\right) .
\end{equation*}%
The random intercept and random slope model is therefore another special
case of the random mixture GLRMM. More generally, multiple random slopes can
be incorporated by taking 
\begin{equation*}
Z(g,i)=\sum_{r=0}^{q}b_{rg}x_{gir},
\end{equation*}%
where $x_{gi0}=1$ and the random coefficient vector has a specified
multivariate distribution.

\subsection{Spatial generalized linear mixed effects models}

A spatial Poisson mixed effects model can also be represented within the
random mixture GLRMM. Let $E$ be a locally compact, second countable
Hausdorff spatial domain, and let $M$ be a locally finite Borel measure on $%
E $. Consider the spatial intensity model 
\begin{equation*}
\lambda (s)=\exp \left\{ \mathbf{X}(s)^{\mathsf{T}}\mathbf{\beta }%
+Z(s)\right\} ,\qquad s\in E,
\end{equation*}%
where $Z$ is a spatial Gaussian random field.

For example, suppose 
\begin{equation*}
Z\sim \mathcal{GP}(0,C_{\theta }).
\end{equation*}%
The directing random measure is 
\begin{equation*}
\Lambda (B)=\int_{B}\exp \left\{ \mathbf{X}(s)^{\mathsf{T}}\mathbf{\beta }%
+Z(s)\right\} M(ds),
\end{equation*}%
such that, conditional on $Z$, the observed point process satisfies 
\begin{equation*}
N\mid Z\sim \func{PRM}(\Lambda ).
\end{equation*}%
This is a log-Gaussian Cox process with covariate dependent intensity. It is
recovered from the random mixture GLRMM by taking 
\begin{equation*}
K=1,\qquad w_{1}=1,\qquad \beta _{1}=\beta ,\qquad Z_{1}=Z,
\end{equation*}%
and thus, spatial Poisson mixed effects models and log-Gaussian Cox
processes belong to the same general framework.

\subsection{Finite mixtures of Poisson regression models}

We now consider a random mixture extension. Suppose that observations arise
from several latent regression components, each having its own regression
coefficient vector. Let $K\in \mathbb{N},$ be a random, almost surely finite
number of components. For each component, let 
\begin{equation*}
\mathbf{\beta }_{j}\in \mathbb{R}^{p},\qquad j=1,\ldots ,K,
\end{equation*}%
and let $w_{j}\geq 0$ be its mixture weight. Consider the intensity density 
\begin{equation*}
\lambda (i)=\sum_{j=1}^{K}w_{j}\exp (\mathbf{x}_{i}^{\mathsf{T}}\mathbf{%
\beta }_{j}).
\end{equation*}%
The corresponding intensity measure on the finite discrete space $%
E=\{1,\ldots ,n\}$, with counting measure $M$, is 
\begin{equation*}
\Lambda (\{i\})=\sum_{j=1}^{K}w_{j}\exp (\mathbf{x}_{i}^{\mathsf{T}}\mathbf{%
\beta }_{j}).
\end{equation*}%
Therefore, we have%
\begin{equation*}
Y_{i}\mid K,\{w_{j},\mathbf{\beta }_{j}\}_{j=1}^{K}\sim \func{Poisson}\left(
\sum_{j=1}^{K}w_{j}\exp (\mathbf{x}_{i}^{\mathsf{T}}\mathbf{\beta }%
_{j})\right) ,
\end{equation*}%
which is a finite random mixture Poisson regression model. Unlike the
ordinary Poisson regression model, the intensity is generated by a sum of
component specific regression intensities. The number of components,
regression coefficients, and weights may all be random and dependent.

It is important to distinguish this construction from a conventional finite
mixture of probability distributions. Here, the component intensities are
added to form a single directing intensity measure; the observed process is
conditionally Poisson with respect to this total intensity.

\subsection{Mixtures of Poisson mixed effects models}

A further extension allows each mixture component to have its own random
effects. Consider 
\begin{equation*}
\lambda (g,i)=\sum_{j=1}^{K}w_{j}\exp \left\{ \mathbf{x}_{gi}^{\mathsf{T}}%
\mathbf{\beta }_{j}+b_{jg}\right\} ,
\end{equation*}%
where $b_{jg}$ denotes the random intercept associated with component $j$
and group $g$. For example, one may specify $b_{jg}\sim N(0,\tau _{j}^{2}),$
while allowing dependence between different components and groups through a
specified joint distribution. The corresponding observation model is 
\begin{equation*}
Y_{gi}\mid \Lambda \sim \func{Poisson}\left[ \sum_{j=1}^{K}w_{j}\exp \left\{ 
\mathbf{x}_{gi}^{\mathsf{T}}\mathbf{\beta }_{j}+b_{jg}\right\} \right] .
\end{equation*}%
This model combines finite mixture regression with random effects modeling.
It allows different latent regression components to exhibit their own group
specific heterogeneity. More generally, the random effects may include
random intercepts, random slopes, spatial Gaussian fields, or other
measurable random fields.

\subsection{Discussion}

The preceding examples demonstrate that several classical models can be
obtained through appropriate restrictions on the random mixture GLRMM. The
main special cases are summarized below.

\begin{center}
\renewcommand{\arraystretch}{1.5} 
\begin{tabular}{lll}
\hline
\textbf{Classical model} & 
\begin{tabular}{l}
\textbf{Number of} \\ 
\textbf{components}%
\end{tabular}
& \textbf{Random effect} \\ \hline
Poisson regression & $K=1$ & $Z_{1}=0$ \\ 
Poisson log-linear model & $K=1$ & $Z_{1}=0$ \\ 
Poisson random intercept GLMM & $K=1$ & $Z_{1}(g,i)=b_{g}$ \\ 
Poisson random slope GLMM & $K=1$ & $Z_{1}(g,i)=b_{0g}+b_{1g}x_{gi}$ \\ 
Log-Gaussian Cox process & $K=1$ & Spatial Gaussian field \\ 
Mixture Poisson regression & Random $K$ & $Z_{j}=0$ \\ 
Mixture Poisson GLMM & Random $K$ & 
\begin{tabular}{l}
Component specific \\ 
random effects%
\end{tabular}
\\ \hline
\end{tabular}
\end{center}

In all these cases, we used the exponential link function $g(u)=e^{u}.$ The
ordinary models are recovered by restricting the mixture structure, whereas
the random mixture GLRMM allows the number of components, weights,
regression parameters, and random effects to vary jointly.

The random mixture GLRMM provides a unified framework for classical Poisson
regression, log-linear models, Poisson generalized linear mixed effects
models, spatial log-Gaussian Cox processes, and finite mixtures of these
models. Its principal extension over the ordinary GLRMM is the simultaneous
introduction of a random number of components, random mixture weights,
component specific regression parameters, and component specific random
effects.

Consequently, the framework accommodates heterogeneity at both the
regression and random effect levels, while preserving the conditional
Poisson random measure structure.

One subtlety is particularly important: the finite mixture construction
above is a superposition of component intensities, not the usual latent
class mixture in which each observation is assigned to exactly one
component. These are different statistical models.

\subsection{Remark on Gaussian linear models}

Although the random mixture GLRMM encompasses Poisson regression and Poisson
mixed effects models, an ordinary Gaussian linear regression model is not
directly a special case of this framework. Indeed, a Gaussian linear model
has the observation structure 
\begin{equation*}
Y_{i}=\mathbf{x}_{i}^{\mathsf{T}}\mathbf{\beta }+\varepsilon _{i},\qquad
\varepsilon _{i}\overset{\mathrm{iid}}{\sim }N(0,\sigma ^{2}),
\end{equation*}%
whereas the random mixture GLRMM specifies a conditionally Poisson random
measure. The two models therefore have different conditional observation
distributions. Similarly, a Gaussian linear mixed effects model of the form 
\begin{equation*}
Y_{gi}=\mathbf{x}_{gi}^{\mathsf{T}}\mathbf{\beta }+\mathbf{z}_{gi}^{\mathsf{T%
}}\mathbf{b}_{g}+\varepsilon _{gi},
\end{equation*}%
is not directly a special case of a random mixture GLRMM. Nevertheless,
Poisson generalized linear mixed effects models are genuine special cases,
as demonstrated above.

Thus, the appropriate scope of the random mixture GLRMM is the class of
conditionally Poisson random measure models with potentially random and
mixture dependent intensity structures, rather than the entire class of
classical linear models. A generalization of the random mixture GLRMM
framework that includes such models and more, is discussed in the next
Section.

\section{Random mixture distributional GLRMM}

\label{sec:distributional-glrmm}We discuss a more general model
specification, that would include Gaussian linear models, as well as
arbitrary random measure specifications. Let $E$ be a locally compact,
second countable Hausdorff space, equipped with its Borel $\sigma $-algebra $%
\mathcal{E}$, and let $M$ be a nonnegative, locally finite Borel measure on $%
E$. Let $\mathbf{X}:E\rightarrow \mathbb{R}^{p}$ be a measurable covariate
function. Let $K$ be an almost surely finite, $\mathbb{N}_{0}$-valued random
variable.

For each $j=1,\ldots ,K$, let 
\begin{equation*}
\eta _{j}(s)=\mathbf{X}(s)^{\mathsf{T}}\mathbf{\beta }_{j}+Z_{j}(s),
\end{equation*}%
where $\mathbf{\beta }_{j}\in \mathbb{R}^{p}$ and $Z_{j}$ is a measurable
random field. Let $w_{j}\geq 0$ denote random mixture weights, and define
the mixture predictor 
\begin{equation*}
\eta _{\mathrm{mix}}(s)=\sum_{j=1}^{K}w_{j}\eta _{j}(s).
\end{equation*}%
More generally, let $\mathcal{H}$ denote the $\sigma $-algebra generated by
all latent mixture variables, including $K$, the weights, regression
parameters, and random fields.

Let $Y$ be a random measure on $E$. Conditional on $\mathcal{H}$, its
distribution is specified by a probability kernel $\mathcal{Q}_{\mathcal{H}}$
belonging to a prescribed family of probability distributions.

We define a random mixture distributional GLRMM by 
\begin{equation*}
{\mathcal{L}(Y\mid \mathcal{H})=\mathcal{Q}_{\mathcal{H}},}
\end{equation*}%
where the conditional distribution is not restricted to the Poisson family.
In particular, the following observation mechanisms are admissible: 
\begin{align*}
Y\mid \mathcal{H}& \sim \mathcal{Q}_{\mathrm{Gaussian}}, \\
N\mid \mathcal{H}& \sim \func{PRM}(\Lambda _{\mathcal{H}}), \\
Y\mid \mathcal{H}& \sim \mathcal{Q}_{\mathrm{negative\ binomial}},\text{ and}
\\
Y\mid \mathcal{H}& \sim \mathcal{Q}_{\mathrm{Bernoulli}}.
\end{align*}%
The particular probability kernel determines the statistical model
represented by the general framework.

\subsection{Gaussian random measure specification}

A particularly important case is obtained when $Y$ is a conditionally
Gaussian random measure. Let $m_{\mathcal{H}}$ be a random signed mean
measure on $E$, and let $C_{\mathcal{H}}$ be a random covariance bimeasure.
We specify 
\begin{equation*}
\mathbb{E}[Y(B)\mid \mathcal{H}]=m_{\mathcal{H}}(B),
\end{equation*}%
and 
\begin{equation*}
\func{Cov}\bigl(Y(B),Y(C)\mid \mathcal{H}\bigr)=C_{\mathcal{H}}(B,C).
\end{equation*}%
As a result, conditional on $\mathcal{H}$, every finite collection 
\begin{equation*}
\bigl(Y(B_{1}),\ldots ,Y(B_{n})\bigr),
\end{equation*}%
is multivariate Gaussian, and we write 
\begin{equation*}
Y\mid {\mathcal{H}}\sim \func{GRM}(m{_{\mathcal{H}}},C{_{\mathcal{H}}),}
\end{equation*}%
where $\func{GRM}$ denotes a conditionally Gaussian random measure. For a
finite discrete observation space, this specification defines an ordinary
Gaussian random vector and hence a finite signed random measure. For general
continuous spaces, existence as a locally finite signed random measure
requires additional regularity conditions. Otherwise, the appropriate object
is a Gaussian random distribution.

\subsection{Example: Gaussian linear regression as a special case}

Let $E=\{1,\ldots ,n\},$ with its discrete topology, and let $M$ be the
counting measure. Consider the classical Gaussian linear model 
\begin{equation*}
Y_{i}=\mathbf{x}_{i}^{\mathsf{T}}\mathbf{\beta }+\varepsilon _{i},\qquad
i=1,\ldots ,n,
\end{equation*}%
where $\mathbf{\varepsilon }\sim N_{n}(0,R).$ Define the random measure 
\begin{equation*}
Y(B)=\sum_{i\in B}Y_{i},
\end{equation*}%
and take 
\begin{equation*}
K=1,\qquad w_{1}=1,\qquad Z_{1}=0.
\end{equation*}%
The conditional mean measure is 
\begin{equation*}
m(B)=\sum_{i\in B}\mathbf{x}_{i}^{\mathsf{T}}\mathbf{\beta },
\end{equation*}%
and its covariance bimeasure is 
\begin{equation*}
C(B,D)=\sum_{i\in B}\sum_{k\in D}R_{ik}.
\end{equation*}%
As a consequence, the resulting model satisfies 
\begin{equation*}
\boldsymbol {Y}\sim N_{n}(X\mathbf{\beta },R),
\end{equation*}%
and thus, ordinary Gaussian linear regression is recovered exactly.

\subsection{Example: Gaussian linear mixed effects model as a special case}

Consider the standard linear mixed effects model 
\begin{equation*}
\boldsymbol {Y}=X\mathbf{\beta }+Z\mathbf{b}+\mathbf{\varepsilon },
\end{equation*}%
where 
\begin{equation*}
\mathbf{b}\sim N_{q}(0,G),\qquad \mathbf{\varepsilon }\sim N_{n}(0,R),
\end{equation*}%
and $\mathbf{b}$ and $\mathbf{\varepsilon }$ are independent. Conditional on 
$b$, we have 
\begin{equation*}
\boldsymbol {Y}\mid \mathbf{b}\sim N_{n}(X\mathbf{\beta }+Zb,R).
\end{equation*}%
This is obtained from the Gaussian random measure specification by taking 
\begin{equation*}
K=1,\qquad w_{1}=1,
\end{equation*}%
and defining 
\begin{equation*}
\eta _{1}(i)=\mathbf{x}_{i}^{\mathsf{T}}\mathbf{\beta }+\mathbf{z}_{i}^{%
\mathsf{T}}\mathbf{b}.
\end{equation*}%
The conditional mean measure is 
\begin{equation*}
m_{\mathbf{b}}(B)=\sum_{i\in B}\left( \mathbf{x}_{i}^{\mathsf{T}}\mathbf{%
\beta }+\mathbf{z}_{i}^{\mathsf{T}}\mathbf{b}\right) ,
\end{equation*}%
and the conditional covariance bimeasure is 
\begin{equation*}
C(B,D)=\sum_{i\in B}\sum_{k\in D}R_{ik}.
\end{equation*}%
After integrating out the random effects, we obtain 
\begin{equation*}
\boldsymbol {Y}\sim N_{n}(X\mathbf{\beta },ZGZ^{\mathsf{T}}+R),
\end{equation*}%
and therefore, the classical Gaussian linear mixed effects model is an exact
special case of the Gaussian random measure GLRMM.

\subsection{Example: Random mixture Gaussian linear mixed effects model}

A further extension allows the regression parameters and random effects to
vary across mixture components. For example, consider 
\begin{equation*}
\boldsymbol {Y}=\sum_{j=1}^{K}w_{j}(X\beta _{j}+Z_{j}b_{j})+\mathbf{%
\varepsilon },
\end{equation*}%
where $K$ is almost surely finite and $\mathbf{\varepsilon }$ has a
specified Gaussian distribution. Conditional on the mixture variables, we
have 
\begin{equation*}
{\boldsymbol {Y}\mid \mathcal{H}}\sim N_{n}\left( \sum_{j=1}^{K}w_{j}(X\beta
_{j}+Z_{j}b_{j}),R\right) {,}
\end{equation*}%
which is a Gaussian random mixture mixed effects model. It allows random
mixture weights, a random number of components, component specific fixed
effects, and component specific random effects, and the ordinary Gaussian
linear mixed effects model is recovered by setting $K=1$ and $w_{1}=1$.
Importantly, this is a mixture of latent regression effects in the
conditional mean; it is not necessarily a finite mixture of Gaussian
probability distributions.

\subsection{Example: Random effects distribution mixtures}

Another important construction is obtained by allowing the random effects
distribution itself to be a mixture. For example, suppose 
\begin{equation*}
\mathbf{b}\mid J=j\sim N_{q}(\mu _{j},G_{j}),
\end{equation*}%
where 
\begin{equation*}
\mathbb{P}(J=j)=\pi _{j},\qquad j=1,\ldots ,K.
\end{equation*}%
Conditional on $b$, let 
\begin{equation*}
\boldsymbol {Y}\mid \mathbf{b}\sim N_{n}(X\mathbf{\beta }+Z\mathbf{b},R).
\end{equation*}%
The marginal response distribution is therefore a finite mixture of Gaussian
linear mixed effects distributions. This construction allows heterogeneous
random effects populations and is particularly useful when different groups
or subpopulations exhibit different regression behavior. It is distinct from
the additive component intensity construction used for Cox processes.

\subsection{Recovery of the Poisson GLRMM}

The original random mixture GLRMM is recovered by choosing the observation
kernel to be conditionally Poisson. Specifically, let 
\begin{equation*}
\Lambda _{\mathcal{H}}(ds)=\lambda _{\mathcal{H}}(s)M(ds),
\end{equation*}%
where 
\begin{equation*}
\lambda _{\mathcal{H}}(s)=\sum_{j=1}^{K}w_{j}g\left( \mathbf{X}(s)^{\mathsf{T%
}}\mathbf{\beta }_{j}+Z_{j}(s)\right) ,
\end{equation*}%
and set 
\begin{equation*}
N\mid \mathcal{H}\sim \func{PRM}(\Lambda _{\mathcal{H}}).
\end{equation*}%
Consequently, we have 
\begin{equation*}
N{\mid \mathcal{H}\sim \func{PRM}(\lambda _{\mathcal{H}}}M),
\end{equation*}%
which is precisely the original random mixture GLRMM. Therefore, the
Gaussian and Poisson random measure models are two different observation
distribution specifications within the broader distributional framework.

\section{Concluding remarks and future directions}

\label{sec:conclusions}This paper introduced a random mixture generalized
linear random measure model (random mixture GLRMM), extending conventional
regression based Cox process models through the incorporation of multiple
latent regression components, random mixture weights, and a potentially
random number of components. The proposed construction provides a flexible
framework for modeling heterogeneous, event generating mechanisms while
retaining the probabilistic structure of Cox processes.

The theoretical development established the random mixture intensity and its
associated directing random measure on locally compact, second countable
Hausdorff spaces, under appropriate local finiteness conditions. A principal
result was the derivation of the exact Laplace functional of the resulting
point process, providing a distributional characterization that accommodates
dependence among the mixture components. The corresponding first and second
order moment measures, together with the covariance structure, further
characterize the variability and dependence induced by the random directing
intensity.

The framework also establishes connections with classical statistical
models. In particular, conventional Poisson regression, Poisson generalized
linear mixed effects models, and log-Gaussian Cox processes are recovered as
special cases under suitable restrictions. The random mixture formulation
extends these models by allowing several component specific regression
structures to contribute simultaneously to a common random intensity.

Several directions merit further investigation.

An important open problem concerns the identifiability of the latent mixture
structure. Different combinations of component parameters, weights, and
numbers of components may generate the same aggregate intensity. Future work
will establish sufficient conditions for identifying the mixture
representation and distinguish identifiability of the directing random
measure from identifiability of its latent components.

The development of statistical inference procedures is equally important.
Maximum likelihood and Bayesian approaches will be investigated for
estimating the mixture weights, regression parameters, random field
parameters, and number of components.

The moment measure analysis can be extended to higher order factorial moment
and cumulant measures, providing a more detailed characterization of the
dependence and clustering properties of the resulting point process. Further
research could also investigate stationarity, isotropy, ergodicity, and
mixing conditions.

Another important direction is the development of asymptotic theory for
parameter estimation, including consistency, convergence of estimated
directing measures, and model selection when the number of mixture
components is unknown.

Although the present framework is based on conditionally Poisson random
measures, its underlying regression and mixture architecture suggests a
broader distributional extension. In particular, Gaussian observation models
could accommodate classical linear regression and linear mixed effects
models, while Bernoulli and negative binomial specifications could
accommodate other generalized linear mixed effects models.

Such extensions require separate conditional observation mechanisms and
appropriate probabilistic constructions. In particular, Gaussian linear
mixed effects models are not special cases of the Cox process GLRMM, but can
be incorporated into a broader distributional random measure framework.

The random mixture GLRMM provides a flexible extension of regression based
Cox processes and establishes a mathematical foundation for studying random
intensities generated by multiple latent regression structures. Its Laplace
functional and moment measure characterization provide the principal tools
for investigating the resulting distributional and dependence properties.

Further developments in identifiability, statistical inference, asymptotic
theory, and alternative observation distributions will help establish the
broader theoretical and practical potential of random mixture models for
random measures.

\section*{Declarations}

\begin{itemize}
\item I have no conflict of interest with the results in this paper.

\item This research received no funding.
\end{itemize}

\bibliographystyle{plainnat}
\bibliography{PPReg}

@article{LiLiuYing2018,
  author  = {Li, X. and Liu, J. and Ying, Z.},
  title   = {Chernoff Index for Cox Test of Separate Parametric Families},
  journal = {The Annals of Statistics},
  year    = {2018},
  volume  = {46},
  number  = {1},
  pages   = {1--29},
  doi     = {10.1214/16-AOS1532}
}

@article{ReissSchmidtHieber2020,
  author  = {Reiss, M. and Schmidt-Hieber, J.},
  title   = {Nonparametric Bayesian Analysis of the Compound Poisson
             Prior for Support Boundary Recovery},
  journal = {The Annals of Statistics},
  year    = {2020},
  volume  = {48},
  number  = {3},
  pages   = {1432--1451},
  doi     = {10.1214/19-AOS1853}
}

@article{AnderesMollerRasmussen2020,
  author  = {Anderes, E. and M{\o}ller, J. and
             Rasmussen, J. G.},
  title   = {Isotropic Covariance Functions on Graphs and Their Edges},
  journal = {The Annals of Statistics},
  year    = {2020},
  volume  = {48},
  number  = {4},
  pages   = {2478--2503},
  doi     = {10.1214/19-AOS1896}
}

@article{MogensenHansen2020,
  author  = {Mogensen, S. W. and Hansen, N. R.},
  title   = {Markov Equivalence of Marginalized Local Independence Graphs},
  journal = {The Annals of Statistics},
  year    = {2020},
  volume  = {48},
  number  = {1},
  pages   = {539--559},
  doi     = {10.1214/19-AOS1821}
}

@article{Li2012,
  author  = {Li, Y. and Brown, P. and Gesink, D. C.
             and Rue, H.},
  title   = {Log Gaussian Cox processes and spatially
             aggregated disease incidence data},
  journal = {Statistical Methods in Medical Research},
  volume  = {21},
  number  = {5},
  pages   = {479--507},
  year    = {2012},
  doi     = {10.1177/0962280212446326}
}

@article{Moller1998,
  author  = {M{\o}ller, J. and Syversveen, A. R.
             and Waagepetersen, R. P.},
  title   = {Log Gaussian Cox Processes},
  journal = {Scandinavian Journal of Statistics},
  volume  = {25},
  number  = {3},
  pages   = {451--482},
  year    = {1998},
  doi     = {10.1111/1467-9469.00115}
}

@book{LastPenrose2017,
  author    = {Last, G. and Penrose, M.},
  title     = {Lectures on the Poisson Process},
  publisher = {Cambridge University Press},
  year      = {2017},
  doi       = {10.1017/9781316104477}
}

@article{wang2026inference,
  title={Inference for stationary Log-{Gaussian} {Cox} point processes using {Bayesian} deep learning: Application to human oral microbiome image data},
  author={Wang, S. and Wikle, C. K. and Micheas, A. C. and Welch, J. L. M. and Starr, J. R. and Lee, K. H.},
  journal={Spatial statistics},
  pages={100973},
  year={2026},
  publisher={Elsevier}
}

@article{zhou2015spatio,
  title={A spatio-temporal point process model for ambulance demand},
  author={Zhou, Z. and Matteson, D. S. and Woodard, D. B. and Henderson, S. G. and Micheas, A. C.},
  journal={Journal of the American Statistical Association},
  volume={110},
  number={509},
  pages={6--15},
  year={2015},
  publisher={Taylor \& Francis}
}

@article{micheas2018sppmix,
  title={sppmix: Poisson point process modeling using normal mixture models},
  author={Micheas, A. C. and Chen, J.},
  journal={Computational Statistics},
  volume={33},
  number={4},
  pages={1767--1798},
  year={2018},
  publisher={Springer}
}

@book{CoxIsham1980,
  author    = {Cox, D. R. and Isham, V.},
  title     = {Point Processes},
  publisher = {Chapman and Hall},
  address   = {London},
  year      = {1980}
}

@book{DaleyVereJones2003,
  author    = {Daley, D. J. and Vere-Jones, D.},
  title     = {An Introduction to the Theory of Point
               Processes: Volume I: Elementary Theory
               and Methods},
  edition   = {2},
  publisher = {Springer},
  address   = {New York},
  year      = {2003}
}

@book{DaleyVereJones2008,
  author    = {Daley, D. J. and Vere-Jones, D.},
  title     = {An Introduction to the Theory of Point
               Processes: Volume II: General Theory
               and Structure},
  edition   = {2},
  publisher = {Springer},
  address   = {New York},
  year      = {2008}
}

@article{GoncalvesDias2023,
  author  = {Gon{\c{c}}alves, F. B. and Dias, B. C. C.},
  title   = {Exact Bayesian inference for level-set {Cox}
             processes with piecewise constant intensity function},
  journal = {Journal of Computational and Graphical Statistics},
  volume  = {32},
  number  = {1},
  pages   = {1--18},
  year    = {2023},
  doi     = {10.1080/10618600.2022.2092117}
}

@article{chen2022hierarchical,
  title={Hierarchical {Bayesian} modeling of spatio-temporal area-interaction processes},
  author={Chen, J. and Micheas, A. C. and Holan, S. H.},
  journal={Computational Statistics \& Data Analysis},
  volume={167},
  pages={107349},
  year={2022},
  publisher={Elsevier}
}

@book{kallenberg2017random,
  title={Random measures, theory and applications},
  author={Kallenberg, O.},
  volume={1},
  year={2017},
  publisher={Springer}
}

@article{TangLi2021,
  title   = "Multivariate Temporal Point Process Regression",
  journal = "Journal of the American Statistical Association",
  volume  = "118",
  number  = "542",
  pages   = "830--845",
  year    = "2021",
  author  = "Tang, X. and Li, L.",
}

@book{Moller2003,
  author    = {M{\o}ller, J.},
  title     = {Spatial Statistics and Computational Methods. Lecture Notes in Statistics},
  publisher = {Springer-Verlag, New York, Inc.},
  year      = {2003},
}

@book{baddeley2016spatial,
  title={Spatial point patterns: methodology and applications with {R}},
  author={Baddeley, A. and Rubak, E. and Turner, R.},
  volume={1},
  year={2016},
  publisher={CRC press Boca Raton}
}

@article{ChenMicheasHolan2020,
  title   = "Bayesian modeling and decision theory for non-homogeneous Poisson point processes",
  journal = "Spatial Statistics",
  volume  = "36",
  pages   = "100412",
  year    = "2020",
  author  = "Chen, J. and Micheas, A. C. and Holan, S. H.",
}

@book{Chiuetal2013,
  author    = {Chiu, S. N.and Stoyan, D. and Kendall, W. S. and Mecke, J.},
  title     = {Stochastic geometry and its applications},
  publisher = {John Wiley \& Sons},
  year      = {2013},
}

@book{LawsonDenison,
  author    = {Lawson, A. B. and Denison, D. G.},
  title     = {Spatial cluster modelling},
  publisher = {Chapman and Hall/CRC},
  year      = {2002},
}

@book{lantuejoul2001geostatistical,
  title={Geostatistical simulation: models and algorithms},
  author={Lantu{\'e}joul, C.},
  series={1139},
  year={2001},
  publisher={Springer Science \& Business Media}
}

@book{Diggle2013,
  author    = {Diggle, P. J.},
  title     = {Statistical analysis of spatial and spatio-temporal point patterns},
  publisher = {CRC press},
  year      = {2013}
}

@article{Micheas2014,
  title   = "Hierarchical {Bayesian} modeling of marked non-homogeneous {Poisson} processes with finite mixtures and inclusion of covariate information",
  journal = "Journal of Applied Statistics",
  volume  = "41",
  number  = "12",
  pages   = "2596-2615",
  year    = "2014",
  author  = "Micheas, A. C."
}

@article{Micheas2019,
  title   = "Cox point processes: why one realisation is not enough",
  journal = "International Statistical Review",
  volume  = "87",
  number  = "2",
  pages   = "306-325",
  year    = "2019",
  author  = "Micheas, A. C."
}

@article{Baetal2023,
  title   = "Pairwise interaction function estimation of stationary {Gibbs} point processes using basis expansion",
  journal = "The Annals of Statistics",
  volume  = "51",
  number  = "3",
  pages   = "1134-1158",
  year    = "2023",
  author  = "Ba, I. and Coeurjolly, J. F. and Cuevas-Pacheco, F."
}

@book{MollerWaag2004,
  author    = {M{\o}ller, J. and Waagepetersen, R. P.},
  title     = {Statistical inference and simulation for spatial point processes},
  publisher = {CRC press},
  year      = {2003}
}

@article{Baddeley2022,
  title   = {Fundamental problems in fitting spatial cluster process models},
  year    = "2022",
  journal = "Spatial Statistics",
  volume  = "52",
  pages   = "100709",
  author  = {Baddeley, A. and Davies, T. M. and Hazelton, M. L. and Rakshit, S. and Turner, R.}
}

@book{Spodarev2013,
  title     = {Stochastic geometry, spatial statistics and random fields: asymptotic methods},
  volume    = {2068},
  Editor = {Spodarev, E.},
  publisher = {Springer},
  year      = {2013}
}

@book{vanLieshout,
  author    = {Van Lieshout, M. N. M.},
  title     = {Markov point processes and their applications},
  publisher = {World Scientific},
  year      = {2000}
}

@article{WuMicheas2022,
  title   = "Modeling {Fourier} expansions using point processes on the complex plane with applications",
  journal = "Communications in Statistics-Simulation and Computation",
  volume  = "53",
  number  = "5",
  pages   = "2207-2224",
  year    = "2022",
  author  = "Wu, W. and Micheas, A C."
}

@article{WuMicheas2024,
  title   = "A New Construction of Covariance Functions for {Gaussian} Random Fields",
  journal = "Sankhya A",
  volume  = "86",
  number  = "1",
  pages   = "530-574",
  year    = "2024",
  author  = "Wu, W. and Micheas, A C."
}

@article{Micheas2025,
  title   = "Random Mixture {Cox} Point Processes",
  journal = "Annals of the Institute of Statistical Mathematics",
  volume  = "77",
  pages   = "289-330",
  year    = "2025",
  author  = "Micheas, A. C."
}

\end{document}